\documentclass[aps,prl,reprint,amsmath,amssymb,superscriptaddress]{revtex4-2}
\usepackage{graphicx}
\usepackage[utf8]{inputenc}
\usepackage{bm}
\usepackage{comment}
\usepackage[colorlinks=true,allcolors=blue]{hyperref}
\usepackage{orcidlink}
\usepackage{appendix}
\usepackage{xcolor}
\newcommand{\hc}{\mathrm{h.c.}}
\newcommand{\vb}{\mathbf{v}}
\newcommand{\F}{\mathcal F}
\newcommand{\B}{\mathbf{B}}
\newcommand{\bs}[1]{\bm{#1}}
\newcommand{\be}{\begin{eqnarray}}
\newcommand{\ee}{\end{eqnarray}}
\newcommand{\nn}{\nonumber}
\definecolor{colorRTD}{rgb}{.2,.2,.7}

\newcommand{\w}{\omega}
\usepackage{booktabs}
\usepackage{threeparttable}
\usepackage{xcolor}
\newcommand{\M}{\mathbf{M}}
\newcommand{\Sh}{\hat{\mathbf{S}}}
\newcommand{\E}{\mathbf{E}}
\newcommand{\e}{\mathbf{e}}

\newcommand{\Sb}{\mathbf{S}}

\begin{document}
\title{Hunting Axions with Altermagnets}

\noaffiliation 

\author{Florian Millo \orcidlink{0000-0002-8248-6635}}
\email{florian.millo@cnrs.fr}
\affiliation{Sorbonne Universit\'e, CNRS, Institut des Nanosciences de Paris, F-75005 Paris, France}
\author{Raffaele Tito D'Agnolo \orcidlink{0000-0002-8271-6840}}
\email{raffaele-tito.dagnolo@ipht.fr}
\affiliation{Universit\'{e} Paris-Saclay, CEA, CNRS, Institut de Physique Th\'{e}orique, 91191, Gif-sur-Yvette, France}
\affiliation{School of Natural Sciences, Institute for Advanced Study, Princeton, NJ 08540, USA.}

\date{\today}
\begin{abstract}
Axions, originally proposed to solve the strong CP problem, are a leading dark matter candidate whose weak interactions make their detection especially challenging. We propose to discover axion dark matter through its coupling to  magnetic eigenexcitations in altermagnets. We discuss a proposal that leverages the large number of spins and the high characteristic resonant frequencies in altermagnets to potentially reach the QCD axion line for masses around one meV. Our setup can also probe new axion dark matter parameter space above the QCD line for masses below one meV. 
\end{abstract}

\maketitle

Dark matter (DM) constitutes about 85\% of the observed matter in the Universe and we obtained the first evidence of its existence nearly a century ago. To this day, its microscopic origin remains unknown and is one of the most fascinating open questions in fundamental physics. Axions are a leading dark matter candidate and their existence could solve two more open problems in our current description of Nature. 

As a dark matter candidate they have a simple and predictive cosmology~\cite{Preskill:1982cy, Abbott:1982af, Dine:1982ah, Adams:2022pbo}. 
Their existence is strongly motivated by string theory, where they are ubiquitous~\cite{Svrcek:2006yi, Arvanitaki:2009fg, Stott:2017hvl} and they might even be needed in any generic theory of quantum gravity~\cite{Reece:2023czb, Aloni:2024jpb}.

Additionally, axions can play a key role in solving two long-standing problems of the Standard Model (SM) of particle physics. The one for which they are best known is the so-called strong CP problem. The neutron EDM is observed to be $ |d_n| \lesssim 1.8 \times 10^{-26} \, e \,\rm cm$ which implies an upper bound on the $\bar \theta$ parameter of the Quantum ChromoDynamics (QCD) Lagrangian, $\bar \theta \lesssim 10^{-10}$. This parameter is expected to be $O(1)$ from general arguments rooted in the well-known symmetries of the SM and lowering it to the observed value would require an accidental cancellation. The axion can elegantly solve this puzzle by relaxing $\bar \theta$ to zero at its minimum~\cite{Peccei:1977hh,Peccei:1977ur,Weinberg:1977ma,Wilczek:1977pj, Vafa:1983tf}.

More recently, the axion has become a possible explanation also for the relative smallness of the Higgs boson mass $m_h$ with respect to the fundamental cutoff of the SM. If we raise this cutoff much above the observed value of $m_h$ we encounter a  problem similar to the strong CP problem. 
The axion could dynamically relax $m_h$ to its observed value in a variety of different ways that generically require new cosmological dynamics~\cite{Graham:2015cka, Geller:2018xvz, Csaki:2020zqz, TitoDAgnolo:2021nhd, TitoDAgnolo:2021pjo, Cheung:2018xnu}. 

In this Letter we propose a new experimental apparatus that aims at detecting axion dark matter through its interaction with electrons. This interaction can resonantly excite magnons, the quanta of collective spin waves in magnetically ordered materials. This includes (anti)ferromagnets, ferrimagnets, and the recently discovered magnetic phase of altermagnets (AM) \cite{Smejkal2022PRX2}. The uniform magnon resonances does not decrease with the size of the sample. Therefore, we can design an experimental apparatus with large linear dimensions to enhance the signal and still probe high axion masses. This can help solve the problem of standard cavity searches for axion dark matter that become challenging for masses above $\mu$eV due to the small cavity volume. Additionally, magnon frequencies are easily tunable over about two orders of magnitude via the application of an external magnetic field. These properties are shared by all magnetically ordered materials mentioned above and are already leveraged in several experimental proposals~\cite{MADMAX2019WhitePaper, MADMAX2019StatusReport, Berlin:2023ubt, RuosoEtAl2016QUAXProposal,QUAX:2020adt, Chang:2025sno}. We choose to focus on altermagnets 
mainly for their high magnon frequencies, e.g. MnF$_2$ has $f_0 \simeq 261.3$~GHz at zero bias field, corresponding to $m_a\simeq$~meV and hosts long-lived magnons surviving from ns to $\mu$s \cite{Rotter1990MnF2MagnonDynamics, Kotthaus1972MnF2}. To fully take advantage of our potential sensitivity at high-frequencies we also give a theoretical proposal for a readout chain that allows to detect signals at hundreds of GHz leveraging single-photon counting techniques demonstrated at 7 and 11.7 GHz~\cite{ Balembois2024SMPD, Pallegoix2026SMPD, May2025cSMPD}. The interest of this proposal goes beyond axion searches with magnons and could in principle enhance the sensitivity of any search targeting feebly interacting particles at tens or hundreds of GHz that are detected through photons. 
Here, however, we mainly focus on the axion coupling to electrons and we evaluate the sensitivity attainable for specified spin contents, magnon lifetimes, and different choices of readout architecture. The main results of the paper are summarized in Fig.~\ref{fig:sensitivity}, where we show that our setup can reach the QCD line and probe new axion parameter space beyond existing astrophysical bounds.
\paragraph{Axion Dark Matter ---}In this Letter, we call ``axion'' any compact boson $a \sim a + 2\pi f_a$,
with the following derivative coupling to electrons 
\be
\mathcal L_{ae}=\frac{g_{ae}}{2m_e}(\partial_\mu a)\bar e\gamma^\mu\gamma^5 e\, . 
\label{eq:ae}
\ee
The axion decay constant $f_a$ determines both the axion periodicity and the typical strength of its coupling to the SM, $g_{ae}\sim m_e/f_a$, but we choose the normalization of $g_{ae}$ in Eq.~\eqref{eq:ae} to make contact with existing literature.
We do not require explicitly that our axion solves the strong CP or Higgs hierarchy problems, but it is useful to keep in mind the prediction for the QCD line, which at leading order in the Chiral Lagrangian is defined by the relation  $m_a^2 \sim m_\pi^2 f_\pi^2/f_a^2$, 
between the axion mass $m_a$ and its decay constant. On this line the axion solves the strong CP problem. This relation does not uniquely determine a coupling to electrons. If we normalize $g_{ae}$ to its natural value $g_{ae}=C_{ae} m_e/f_a$, $C_{ae}$ can still span several orders of magnitude without spoiling the solution to the strong CP problem. We take as benchmarks the DFSZ expectation~\cite{Dine:1981rt,Zhitnitsky:1980tq}, where $C_{ae}$ exists at tree-level and can be as large as $C_{ae} \sim O(1)$, and the KSVZ expectation~\cite{SHIFMAN1980493, PhysRevLett.43.103} where it is generated at loop-level and is of order $C_{ae} \sim 10^{-4}$~\cite{Chang:1993gm, di_cortona_qcd_2016}. 

In this work, we are going to consider axions with masses $m_a \ll$~eV. In this limit axion dark matter behaves as a classical field~\cite{Bao:2025nsd}, for convenience we are going to split the field into two complex components that we can write as~\cite{OHare:2017yze, Foster:2017hbq}
\be
a(t, \mathbf{x}) = \sum_{\vb} \frac{\sqrt{\rho_{\rm DM}}}{\sqrt{2}m_a}\sqrt{\Delta v^3 f(\mathbf{v})}e^{-i(\w_a(v) t - m_a \vb \cdot \mathbf{x} + \phi_\vb)}\, ,
\label{eq:axion_dm}
\ee
plus its hermitian conjugate.
Here $v=|\vb|$, $\w_a(v) \simeq (1+v^2/2)m_a$, and $\rho_{{\rm DM}} \simeq 0.4\, {\rm GeV}/{\rm cm}^3$~\cite{Weber:2009pt}. The interval $\Delta v$ can be thought of coming from our finite experimental resolution. The function $f(\vb)$ is the velocity distribution of dark matter in the laboratory which, as shown in Section~\ref{app:DM}, gives the axion field a small velocity $v_0\simeq 10^{-3}$ spread around the sun's velocity $v_\odot\simeq 10^{-3}$. The smallness of the velocity dispersion in the galaxy means that the axion field is highly coherent in time, and can be considered monochromatic over about $10^6$ oscillation periods. For this reason we aim at enhancing the signal by using a resonator, in particular by exciting a magnon mode in an altermagnet. Other interesting experimental proposals targeting $g_{ae}$ can be found in~\cite{Brandenstein:2022eif,Berlin:2023ubt, Chang:2025sno, Chigusa:2020gfs, Mitridate:2020kly, Crescini:2018qrz,QUAX:2020adt, Chigusa:2023hms, Hochberg:2016ajh, Hochberg:2016sqx, Chen:2022pyd,Graham:2017ivz, Giannotti:2017hny}. 

%%%%%%%%%%%%%%%%%%%%%%%%%%%%%
\begin{figure}[!t]
    \centering
    \includegraphics[width=\linewidth]{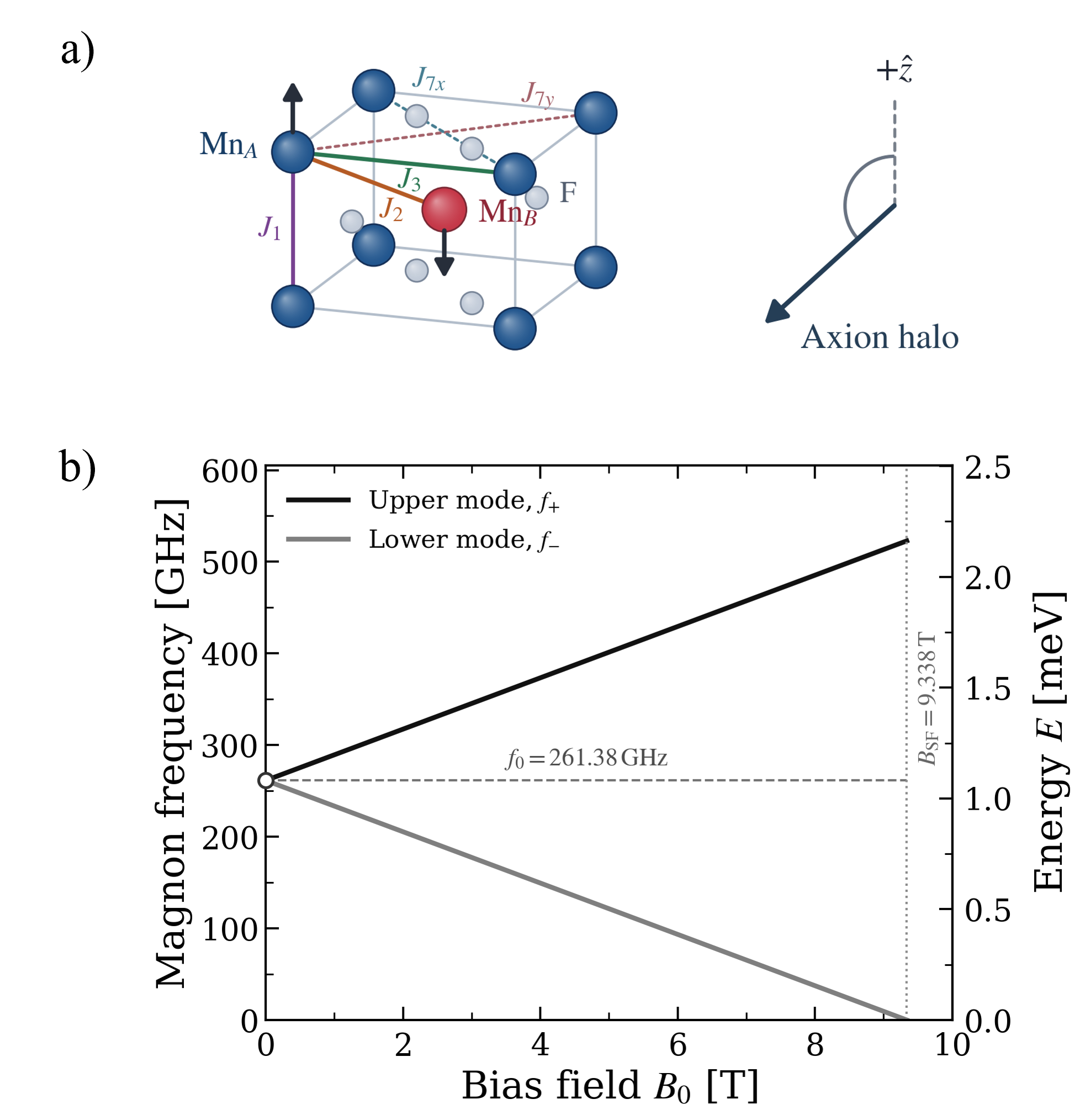}
    \caption{
    (a) Magnetic unit cell of rutile MnF$_2$, with Mn sublattices
    $A$ (blue) and $B$ (red) and fluoride ions (pale spheres).
    The separate arrow indicates the direction of the axion halo.
    The orange bond $J_2$ connects the two sublattices and has
    Mn--Mn separation $\ell=3.82$\,\AA. The green bond $J_3$ lies
    in the basal plane. The crystal schematic is adapted from
    Fig.~1(a) of Morano \emph{et al.}~\cite{Morano2025MnF2} under
    \href{https://creativecommons.org/licenses/by/4.0/}{CC BY 4.0},
    with laboratory axes and the axion-halo annotation added.
    (b) Calculated uniform magnon resonances $f_\pm$ ($\mathbf{q}\approx0$)
    for a bias field $B_0 \parallel \hat{z}$.
    The bias field spans $0$--$10\,\mathrm{T}$, and the curves end
    at the marked spin-flop field $B_{\mathrm{SF}}=9.338\,\mathrm{T}$.
    The exchange parameters used here are $J_1=-0.056\,\mathrm{meV}$,
    $J_2\simeq+0.3045\,\mathrm{meV}$, and $J_3=+0.008\,\mathrm{meV}$ \cite{hagiwara_antiferromagnetic_1996}.
    The uniform mode calculation uses $J_2$ and the effective
    easy-axis anisotropy $K\simeq0.01904\,\mathrm{meV}$, yielding
    $f_0=261.38\,\mathrm{GHz}$ $(\simeq1.08\,\rm meV)$.} 
    \label{sketchAM}
\end{figure}
%%%%%%%%%%%%%%%%%%%%%%%%%%%%%%%%

\paragraph{Altermagnets ---} Altermagnets host two sublattices, $A$ and $B$ [Fig.~\ref{sketchAM}(a)], carrying equal and opposite magnetic moments so the net magnetization vanishes, as in an antiferromagnet, but the two sublattices are related by crystal rotation rather than by inversion or translation \cite{Smejkal2022PRX1}. This rotational relation is the defining feature of altermagnetism and is what lets the two magnon branches split in momentum space even though the material is magnetically compensated. 
For concreteness, we focus on MnF$_2$. Its uniform resonance linewidths can be as narrow as 0.2~Oe at 4.2~K, corresponding to $\tau\simeq0.3$--$0.6~\mu$s~\cite{Kotthaus1972MnF2}, and long wavelength magnons relax at rates of $10^{5}$--$10^{6}$ Hz between 1.4 and 10~K, i.e.\ $\tau\sim1$--$10~\mu$s~\cite{Barak1980}. Moreover, large wavevector magnons have been observed to live as long as $\sim3~\mu$s~\cite{Rotter1990MnF2MagnonDynamics}. 

At zero bias field, the two Mn sublattices $A$ and $B$ of MnF$_2$ carry equal and opposite moments. The $\hat{z}$ axis is the tetragonal and magnetic easy axis direction [Fig.~\ref{sketchAM}(a)]. A fourfold rotation around this axis, followed by a half-cell translation along each crystallographic axis, exchanges the two sublattices \cite{Smejkal2022PRX1,Morano2025MnF2}. Physically, each sublattice supports its own sense of spin precession (its chirality): following the bond labels in
Fig.~\ref{sketchAM}(a), $J_1$ couples sites within each sublattice
along $\hat{z}$, and $J_3$ couples sites within each sublattice in the
$\hat x-\hat y$ plane. In the parameter set used here, $J_1<0$ and $J_3>0$.
The dominant antiferromagnetic exchange $J_2>0$ couples each Mn
site to eight neighbors on the opposite sublattice. An effective easy-axis term $-K\sum_i(S_i^z)^2$, with $K>0$, stabilizes the collinear order along $+\hat{z}$.
Because sublattices $A$ and $B$ see slightly different local environments along different crystal directions, i.e. $J_1\neq J_2$, the two branches pick up an anisotropic, direction-dependent energy splitting -- the $d$-wave spin splitting characteristic of altermagnets (analog to the d-wave superconductor) \cite{Smejkal2022PRX2} -- on top of the uniform exchange and anisotropy energies that set the overall magnon bandwidth. We propose using the two chiral branches of a $d$-wave altermagnet for the next generation of axion-magnon coupling detection schemes. Near zero momentum, $q\simeq0$, the bias field tunes the frequencies of the two Kittel-like magnon modes in the altermagnet. In the axially symmetric magnon model, both sublattices participate in each mode, and the two modes have opposite circular polarizations. In the following, we use the exchange-anisotropic model~\cite{Morano2025MnF2, jin2025strongcouplingchiralmagnons} for calculating the antiferromagnetic resonance frequencies of MnF$_2$. We use $H_{\rm ex}=\sum_{(i,j)}J_{ij}\mathbf S_i\cdot\mathbf S_j$, with each bond counted once. A bias field $B_0$ along $z$ gives the Zeeman energy $h_0=g\mu_B B_0$. Following mainly Ref.~\cite{Morano2025MnF2}, we include the two inequivalent seventh-neighbor exchange couplings $J_{7x}$ and $J_{7y}$. Their difference governs the altermagnetic contribution to the magnon
splitting in MnF$_2$. For $A$ ordered along $+z$ and $B$ along $-z$, the quadratic Holstein--Primakoff Hamiltonian is
\begin{equation}
\begin{aligned}
&\hat H_2=\sum_{\mathbf q}\big[(C_{\mathbf q}+D_{\mathbf q}+h_0)\hat n_{A,\mathbf q}+(C_{\mathbf q}-D_{\mathbf q}-h_0)\hat n_{B,\mathbf q}\\
&+G_{\mathbf q}(\hat b_{A,\mathbf q}\hat b_{B,-\mathbf q}
+\mathrm{h.c.})\big],
\end{aligned}
\label{eq:H}
\end{equation}
where $\hat n_{s,\mathbf q}=\hat b^\dagger_{s,\mathbf q}
\hat b_{s,\mathbf q}$ is the magnon number density. With $\{q_x,q_y,q_z\}$ along the crystallographic $\{\hat{x},\hat{y},\hat{z}\}$ axes, respectively.  In the following discussion, we let $(X,Y,Z)=(|x|q_x,|x|q_y,|z|q_z)$ where absolute values are the lengths along the respective axes. The eight inter-sublattice $J_2$ bonds have displacement vectors $\boldsymbol{\delta}=(\pm |x|/2,\pm |x|/2,\pm |z|/2)$, with independent signs and common length $\ell=\tfrac12\sqrt{2x^2+z^2}\approx3.82$\,\AA. The magnon coefficients are: $C_{\mathbf q}/S= 8J_2+2K+2J_1(\cos Z-1)+2J_3(\cos X+\cos Y-2)+2(J_{7x}+J_{7y})(\cos X\cos Y-1); D_{\mathbf q}/S = 2(J_{7y}-J_{7x})\sin X\sin Y; G_{\mathbf q}/S = J_2\sum_{\boldsymbol{\delta}}\rm exp(i\ell\,\mathbf q\cdot\hat{\boldsymbol{\delta}})= 8J_2\cos(X/2)\cos(Y/2)\cos(Z/2)$ where $\hat{\boldsymbol{\delta}}=\boldsymbol{\delta}/\ell$ and $S$ is the effective spin number (5/2 for MnF$_2$). The two magnon frequencies in the collinear phase are
\begin{equation}
\omega_{\nu,\mathbf q}
=\sqrt{C_{\mathbf q}^{\,2}-G_{\mathbf q}^{\,2}}
+\nu(D_{\mathbf q}+h_0),\qquad \nu=\pm1.\label{eq:magnondisprel}
\end{equation}
At $\{\mathbf q\approx0,D_{\mathbf 0}\approx0\}$, the two uniform resonances share the zero field gap $\Delta_0=2S\sqrt{K(8J_2+K)}\simeq1.08\,\rm meV$. The bias field (Zeeman field) splits these resonances by $2g\mu_B|B_0|$, as shown in Fig.~\ref{sketchAM}(b) in terms of linear frequencies $f_{\nu,\bs q}=\omega_{\nu,\bs q}/2\pi$ in GHz. A fit formula for Fig.~\ref{sketchAM}(b) is simply $f_{\pm}(B_0)=261.38\rm \pm(\gamma/2\pi) B_0$. We use this formula when sweeping the frequencies in our axion--magnon haloscope.

\paragraph{Experimental Setup ---} We consider multiple slabs of altermagnetic material (the emitter) immersed in a static magnetic field and cooled to cryogenic temperatures. We focus on a setup similar to~\cite{MADMAX2019StatusReport, MADMAX2019WhitePaper, Berlin:2023ubt} where the thickness of the slabs $d$, the thickness of the vacuum gaps $s$ and the area $A$ is the same for all slabs. When a magnon mode of the emitter is excited, the resulting oscillating magnetization leads to electromagnetic emission from its boundaries. The emission is driven by surface currents, so we focus on designs that maximize the total area of the emitter. If the spins are polarized along the $\hat z$ direction, the two magnon modes $\nu=\pm$ correspond to circularly polarized EM waves in the $\hat x-\hat y$ plane. A flat mirror sits behind the emitter to send the backward half of the radiation forward again. The beam leaves the magnet bore, and an off-axis focusing mirror downstream shrinks it from the full emitter area onto a sapphire quarter-wave plate and then a horn. The horn feeds the receiver.

The back mirror and focusing paraboloid mirror can be made of diamond-turned aluminium or OFHC copper. The choice of material keeps Ruze losses~\cite{Ruze1966} negligible at our highest frequencies~\cite{Vukobratovich1998,Toland2003,Kain2023SCALES, Baryshev2001ALMAoptics}. The focusing mirror is followed by a sapphire quarter-wave plate that could be built following the same design demonstrated in~\cite{Hanany2005,Pisano2006,Savini2006} for half-wave plates. This makes our circularly polarized light linearly polarized. Finally the horn, which can be corrugated or spline-profile, is a standard catalogue part at our frequencies~\cite{ClarricoatsOlver1984, Wylde1984, WyldeMartin1993}. The waveguide connecting the horn to the frequency conversion system is also standard and has been mass-produced at our frequencies~\cite{Anferov:2019xrz, Mahieu2012ALMAB7, Kerr2013ALMANA}. This discussion of the optics carrying the signal from the emitter to the receiver is meant as an illustration and should be considered as a proposal only for frequencies between 30 and 500 GHz. At lower frequencies a different setup similar to~\cite{Berlin:2023ubt, MADMAX2019WhitePaper, MADMAX2019StatusReport} would be more appropriate. We do not focus on this aspect of the experiment any further because transmitting signals from a few to a few tens of GHz is an experimental task that has been performed by other detectors for decades. This whole apparatus enters our calculations as an overall efficiency $\epsilon_{\rm opt}\simeq 0.6$ that we estimate in Section~\ref{app:apparatus}. We implicitly assume that this apparatus and the readout discussed in the next section are shielded from external radiation to a level that makes it negligible compared to the thermal noise that we compute in Section~\ref{app:conversion}.

The closest existing approach to our setup is~\cite{Berlin:2023ubt} which in turn was inspired by MADMAX~\cite{MADMAX2019WhitePaper, MADMAX2019StatusReport}. The structure of the multilayer emitter is the same as in the above proposals and it leverages the same coherent sum of signal emissions over multiple slabs. We differ in the choice of material and in the proposal for a readout that allow us to target higher frequencies and go beyond the standard quantum limit. 

%%%%%%%%%%
\paragraph{Readout ---} Single photon counting at microwave frequencies with dark counts as low as a few to a few tens per second has been demonstrated at 7 GHz~\cite{Balembois2024SMPD, Pallegoix2026SMPD} and 11.7 GHz~\cite{May2025cSMPD}. In our axion projections we use cSMPD2 (highest sensitivity) of~\cite{May2025cSMPD} where a dark count rate of $\Gamma_d \simeq 1.2\,\rm s^{-1}$ and efficiency $\epsilon_{\rm qubit} \simeq 0.35$ have been measured. To go from the signal frequency to this detection frequency we envision to use a frequency converter based on the kinetic inductor proposed in~\cite{Pechal2017}. A thin wire of NbN or NbTiN can act as a weakly non-linear element described by the Hamiltonian
\be
H_{\rm KI} = \frac{\phi^2}{2L}-\frac{\phi^4}{4 L^3 I_*^2}\, .
\ee
Here $I_*$ is the cross-over current~\cite{Vissers_2015}, $\phi$ is the flux difference across the inductor, and $L$ the low-current inductance of the wire. We design the system to support three modes, $ \phi = \phi_a( a+ a^{\dagger}) + \phi_b( b+ b^{\dagger})+\phi_c( c+ c^{\dagger})$, where $\{ a,  b, c\}$ are the ladder operators of the modes. This can be realized in different ways, $\{ a,  b,  c\}$ can be the modes of a lumped-elements circuit where the non-linear element is embedded, as in~\cite{Pechal2017}. Alternatively $a$ could be the mode of a cavity as in~\cite{Braggio:2024xed}. We stress that here we do not focus on a specific realization of the frequency converter. We describe a theoretical proposal and compute the experimental requirements needed to reach interesting sensitivity to axion dark matter.

If we pump coherently one of the modes $ c\to  c+\sqrt{n_p}$, perform a rotating wave approximation and move to the frame co-rotating with the pump, we obtain the effective Hamiltonian
\begin{equation}
 H_{\rm conv}=\omega_a a^\dagger a+\omega_b b^\dagger b+g\big( a b^\dagger+{\rm h.c.}\big)\, .
 \label{eq:H_conv}
\end{equation}
We give more details on $g$ and the terms that we dropped in $ H_{\rm conv}$ in Section~\ref{app:conversion}. Time evolution under $ H_{\rm conv}$ turns a coherent state of $ a$ into a coherent state of $ b$, allowing us to readout mm-wave signals with the single photon microwave counters mentioned above, provided that $\w_a-2\w_c=\w_b\simeq$~11.7~GHz. We note that the axion signal can be treated as a mixture of coherent states weighted by a classical probability distribution~\footnote{Any quantum effect in the DM state is out of reach of current experiments~\cite{Bao:2025nsd}.}, since we can think of the axion as an incoherent superposition of classical fields and describe the radiated electric field as in~\cite{PhysRev.131.2766}. A perfect converter simply shifts the frequency of this mixture. If we neglect the pump width compared to the signal width the converted photon signal conserves its original width in frequency space. We discuss in Section~\ref{app:conversion} the effects of a finite pump width $\kappa_c$.

The modes $a, b$ leak into their own ports with coupling strength $\kappa_{a,b} \gg \kappa_c$. To keep thermal noise below the dark count rate of the receiver we need $\kappa_{a}\lesssim 2\pi\times130$~MHz, as shown in Section~\ref{app:conversion}. If we take $\kappa_b \simeq \kappa_a$, saturating the upper bound form thermal noise, then we only require $n_p \gtrsim 750$ to maximize the frequency conversion efficiency at most axion masses. The calculation of $n_p$ is given in Section~\ref{app:conversion}. We start our scan at 30 GHz to avoid having $n_p$ too large. The biggest unknown in this proposal is the impact of pump noise and heating on the total noise budget. We consider~\cite{May2025cSMPD} as a demonstration that a quantum device based on pumped four-wave mixing can be operated with the 1.2/s dark counts quoted above, but this is not a direct demonstration of our setup. We hope that this work inspires a concrete experimental realization and direct measurements. We also note that the required pump power can be reduced by increasing the quality factors of mode $a$ and/or $b$. 

Such a setup could benefit searches for weakly interacting particles beyond what we propose here, as it allows any photon signal to be read out beyond the standard quantum limit in a broad range of frequencies. We note, however, that each converter can cover a limited frequency range due to the image process that we dropped in Eq.~\eqref{eq:H_conv} and we describe in Section~\ref{app:conversion}. To probe our whole axion mass range (30 to 500~GHz) one would need between 14 and 140 devices, depending on their design, as discussed in Section~\ref{app:conversion}.

In addition to this powerful, but untested readout we also show axion projections based on well-tested amplifiers~\cite{Cha2018LNA,Cha2017LNA,Hwang2016Band1,Yagoubov2020Band2,Kerr2014Band36,Asayama2014Band4,Belitsky2018Band5,Hunter2016Receivers,Carpenter2020ALMARoadmap, Kamikura2006Band8} that have already been used in a dark photon dark matter search at our highest frequencies~\cite{Hanimura2026DPDM}. We take their noise power spectral density to be $S_{\rm noise}(\w)=4\w$ above 84 GHz~\cite{Kerr2014Band36,Asayama2014Band4,Belitsky2018Band5,Hunter2016Receivers,Carpenter2020ALMARoadmap, Kamikura2006Band8} and conservatively $S_{\rm noise}(\w)=7\w$ below 84 GHz~\cite{Cha2018LNA,Cha2017LNA,Hwang2016Band1,Yagoubov2020Band2}. 

\paragraph{Signal ---}The interaction Hamiltonian between axions and the two magnon branches ($\nu=\pm 1$) is \cite{Mitridate:2020kly, ChigusaEtAl2024FiniteSize}
\be
 H_a&=\sum_{\nu,\bm q}\left[\w_{\nu \bm q} c_{\nu\bm q}^{\dagger} c_{\nu\bm q}+(\lambda_{\nu\bm q}(t) c_{\nu\bm q}^{\dagger}+\hc)\right],
 \label{eq:coupling}
\ee
where $c_{\nu\bm q}, c_{\nu\bm q}^{\dagger}$ are the annihilation and creation operators of the magnon eigenmodes. The effective coupling between axions and magnons is 
\be
\lambda_{\nu\bm q}(t)&=\frac{g_{ae}}{2m_e}\sqrt{2N_s S}\,
 \,\xi_{\bm q} \F_{\nu\bm q}(0)\left.( \nabla a(t, \bm x)\cdot \hat{\mathbf{S}}_\nu)\right|_{\mathbf{x}=0} \, , \label{eq:lambda}
\ee
where we kept the leading term in the small axion momentum and $\hat{\mathbf{S}}_\nu$ gives the two circular polarizations transverse to the Néel vector.
The magnon source $\lambda_{\nu\bm q}$ is proportional to the axion-electron coupling $g_{ae}$ in Eq.~\eqref{eq:ae} and to the number of magnetic sites $N_s$ in each AM sublattice. The spatial form factor $\mathcal F_{\bm q}(\bm k_a)$ can be written in general as
\be
\mathcal F_{\bm q}(\bm k_a)=\frac1N\sum_{\bm r}
e^{i(\bm k_a-\bm q)\cdot\bm r} \simeq \prod_{j=x,y}\operatorname{sinc}\!\left(\frac{(k_a-q)_j L_j}{2}\right) 
\label{eq:formfactor}
\ee
for a normalized plane wave mode of a homogeneous rectangular altermagnetic target. 
In Section~\ref{FormFactor} we show the values of $\F_{\bm q}(\bm k_a)$ that we use in our sensitivity curves as a function of frequency and of the size of the emitter slabs. The dimensionless factor $\xi_{\bm q}$ entering Eq.~\eqref{eq:lambda} is defined by $\xi_{\bm q}^{2}=\sqrt{(C_{\bm q}-G_{\bm q})/(C_{\bm q}+G_{\bm q})}$. At vanishing magnon momentum, $C_0=S(8J_2+2K)$ and $G_0=8SJ_2$, hence $\xi_0=((C_0-G_0)/(C_0+G_0))^{1/4}=(K/(8J_2+K))^{1/4} \simeq 0.2968$ for $J_2\simeq 0.3045\,\mathrm{meV}$ and $K\simeq 0.01904\,\mathrm{meV}$ \cite{hagiwara_antiferromagnetic_1996}. 

We are now ready to compute the signal induced by the axion in an altermagnet.
For simplicity we do not write explicitly the coupling of magnons to a thermal bath in Eq.~\eqref{eq:coupling}, but add by hand a finite width to their equation of motion. In this way the damped mode equation is 
\be
\dot c_{\nu}=-\left(i\w_{\nu}+\frac{\kappa_{\nu}}{2}\right)c_{\nu}
-i\lambda_{\nu} \, , \label{eq:motion}
\ee
where $\kappa_\nu\equiv \w_\nu/Q_{\rm eff}(B_0,\tau_\nu)$. From now on we focus on $|\bm q|\approx 0$, due to the larger lifetime of low momentum modes, and drop the subscript $\bm q$ here and in the following. We approximate the total magnon linewidth by the sum of its intrinsic and inhomogeneous contributions. The effective quality factor for each branch is then
\begin{equation}
Q_{\mathrm{eff}}(B_0,\tau)
= \frac{f_\pm(B_0)}
       {\Delta f_{\mathrm{int}}(\tau)
        +\Delta f_{\mathrm{inhom}}(B_0)}.
\label{qeffective}
\end{equation}
For a precession amplitude that decays as $e^{-t/\tau}$, the intrinsic full width at half maximum is $\Delta f_{\mathrm{int}}(\tau)=1/(\pi\tau)$. Spatial variations of the bias field across the sample give $\Delta f_{\mathrm{inhom}}(B_0)\simeq (|\gamma|/2\pi)\Delta B_0(B_0)$. This contribution can dominate for long-lived magnons. We adopt field linewidth of $1\,\mathrm{mT}$ at $|B_0|=9\,\mathrm{T}$ as a benchmark. In practice, a field variation exceeding $\Delta B_{0,\max} = 1\,\mathrm{mT}$ at $B_0 = 9\,\mathrm{T}$ (corresponding to a frequency spread $\Delta f_{\mathrm{inhom}} > 28\,\mathrm{MHz}$) indicates degraded field homogeneity, requiring recalibration of the electromagnet [see discussion in \ref{app:qualityfactorsupplemental}]. 

The excited magnon mode generates an oscillating magnetization
\be
\M_\nu = \frac{2\mu_B}{V}\sqrt{2S N_s} \xi_0 \Sh_\nu \left\{\begin{array}{cc} c_+(t) & \nu=+ \\
c_-^*(t) & \nu = -\end{array}\right. \, , 
\ee
which leads to electromagnetic radiation being emitted from the boundaries of each altermagnetic slab of thickness $d$,
\be
\E^\nu_{\rm sig}
= -\,\frac{\mu_{\nu}\,\mathbf{M}_{\nu} e^{-i \w d/2}}{\mu_{\nu} + i\, n_{\nu} \cot\!\left(n_{\nu} \w d/2\right)}\, .\label{eq:Esig}
\ee
Here $\mu_\nu(n_\nu)$ is the magnetic permeability (refractive index) of the material and $\w$ the frequency of the signal. In terms of Hamiltonian parameters we have
\be
\mu_\nu = \frac{\w-\w_\nu+i \kappa_\nu/2}{\w-\w_\nu+\w_M+i \kappa_\nu/2}\, ,\quad n_\nu=\sqrt{\epsilon_r \mu_\nu}\, .
\label{eq:mu_nu}
\ee
Here we defined $\w_M \equiv \xi_0^2 \mathcal{F}_\nu( \mathbf{k}_a) (4\mu_B^2/V)SN_s $. Our results differ from~\cite{Berlin:2023ubt} in the imaginary terms due to a different choice of dissipation model. From Eq.~\eqref{eq:Esig} and the area of the slab $A$ we can easily obtain the signal power $P_{\rm sig}^\nu = \langle |\Gamma_N\E_{\rm sig}^\nu|^2\rangle A$, where $\langle \cdot \rangle$ is both a time average and an ensemble average over $\phi_{\mathbf v}$. The function $\Gamma_N(\w)$ depends on frequency and parametrizes the response of a setup with $N$ layers separated by vacuum gaps. It can be defined recursively as
\be
\Gamma_n=1+\frac{g\,t\,\big(\Gamma_{n-1}-g\,\rho_{n-1}\big)}{1-g^2r\,\rho_{n-1}},\qquad \Gamma_1=1 \, ,
\label{eq:rec-Gamma_main}
\ee
where $t (r)$ is the transmission (reflection) coefficient of one slab (which includes propagation across both boundaries and the material), $\rho_{n-1}$ is defined recursively as $\rho_n=r+(g^2t^2\rho_{n-1})/(1-g^2r\,\rho_{n-1})$, $  \rho_1=r$  and $g\equiv e^{i k s}$ is the phase picked up by the signal while traversing a gap of thickness $s$ between slabs. The calculation leading to Eq.~\eqref{eq:rec-Gamma_main} is provided in Section~\ref{app:transmission}. For a lossless ``transparent mode'' setup $g t = 1$ and $\rho_{n-1}=0$, giving $\Gamma_N=N$, but for our sensitivity curves we assume that only a single set of slabs of fixed thickness is provided so we operate away from this point at most frequencies. In some cases $\Gamma_N$ can exceed $N$ since the emitter behaves effectively like a cavity where the signal field is reflected multiple times before leaving it. We note that any $\Gamma_N \sim N_* > 1$ is realized over a bandwidth $\Delta \w$ determined by losses and out-couplings that scales as $\Delta \w \sim 1/N_*$, i.e. our setup respects the area law $P_{\rm sig} \sim N_*$. More explicitly, we have for the signal power (a detailed calculation can be found in Section~\ref{app:signal})
\begin{equation}\label{eq:Psig}
\begin{aligned}
P_{\rm sig}&=2\frac{g_{ae}^2}{m_e^2}\frac{\mu_B^2 A}{V^2} \xi_0^4 (S N_s)^2\, \rho_{\rm DM}  I_P\\
I_P &=\int d^3 v \frac{|\Gamma_N|^2 |\mu_\nu|^2 f(\mathbf{v}) |\vb \cdot \hat{\mathbf{S}}_\nu|^2 |\mathcal{F}_{\nu}(m_a \mathbf{v})|^2}{|\mu_{\nu} + i\, n_{\nu} \cot\!\left(n_{\nu} \w_a(v) d/2\right)|^2}\\
&\times \frac{1}{[(\w_a(v)-\w_\nu)^2+\kappa^2/4]}\,
\end{aligned}
\end{equation}
where we suppressed the dependence of $\{\Gamma_N, \mu_\nu, n_\nu\}$ on frequency to improve readability, but they are all evaluated at $\w_a(v)$. $P_{\rm sig}$ is the relevant quantity for a readout based on amplifiers. We did not include the response of the amplifier because it is approximately constant over the width of the signal. For the photon counter readout we can define $I_\Gamma$ to be the same as $I_P$, but with an extra $\w_a(v)$ at the denominator of the integrand, then the rate of signal photons is simply $\Gamma_{\rm sig}=P_{\rm sig}(I_\Gamma/I_P)$. Whenever the width of the photon counter becomes important (i.e. smaller than that of the axion) we replace $I_\Gamma$ with $I_\Gamma^\prime$, given in Eq.~\eqref{eq:finiteKs}. 

As expected the signal in Eq.~\eqref{eq:Psig} depends on the total area of the sample, rather than the volume, since signal radiation comes from surface currents. This is why a multilayer setup that maximizes the area is preferred, as in~\cite{MADMAX2019StatusReport, MADMAX2019WhitePaper, Berlin:2023ubt, Koppell:2025dmt}.

%%%%%%%%%%%%%%%%%%%%%%%%%%%%%%%%%%%%%%%%%%%%%%%%%%%%

%%%%%%%%%%%%%%%%%%%%%%%%%%%%%%%%%%%%%%%%%%%%%%%%%%%%
\paragraph{Experimental Parameters and Sensitivity ---}  We imagine that the slabs in the emitter have been bought in one solution at a fixed thickness, so when plotting our sensitivity projections in Fig.~\ref{fig:sensitivity} we do not optimize the thickness at every axion mass, as is sometimes done in the literature. Instead, our sensitivity curves represent what can be achieved with a single experimental apparatus. At each axion mass we optimize the width of the gaps $s$, the number of slabs $N$ and the external magnetic field $B_0$, since these are parameters that can be tuned if the apparatus is built following the design proposed in~\cite{MADMAX2019StatusReport, MADMAX2019WhitePaper}. We always keep the total number of slabs below $N_{\rm max} =100$. We fix the area of a slab to $A=0.8$~m$^2$ and the thickness to $d=2$~mm. This is well below the fracture point of the material, as shown in Section~\ref{app:breaking}. The total MnF$_2$ mass for this choice of area and thickness amounts approximately to $628$ kg, with density $\rho=3.98\;\mathrm{g/cm^{3}}$~\cite{Melcher1970MnF2}.
There is no single choice of $(A,d)$ that maximizes the sensitivity at every axion mass. Here in the main text we show a compromise between reaching the QCD line at $m_a\simeq$~meV and probing parameter space below astrophysical bounds also at lower masses (with a photon counter). Increasing $A$ is only beneficial at low masses ($m_a \ll 1/(v_a \sqrt{A})$), as the form factor in Eq.~\eqref{eq:formfactor} gives $P_{\rm sig} \propto A^{-1/2}$ at higher masses. 
Increasing $d$ improves the sensitivity dip and allows to cover almost all DFSZ motivated values of $g_{ae}$ at $m_a\simeq 1$~meV for $d=4$~mm. The price is a reduced sensitivity at smaller frequencies and a smaller frequency range covered on the QCD line (i.e. a narrower sensitivity dip). A more detailed discussion of the impact of $A$ and $d$ on the sensitivity and sensitivity projections for different combinations of the two parameters is given in Section~\ref{app:mnf2reach}, while in Section~\ref{app:reachmagnonlifetimes} we show that our sensitivity is not strongly affected by the choice of magnon lifetime and we can reach DFSZ sensitivity with lifetimes as short as $\tau = 285$~ns.

Our main result is summarized in Fig.~\ref{fig:sensitivity}, where we fix $\tau=2\,\mu$s and $\Delta B_{\rm max}=1$ mT. The upper bound to the frequency range considered in Fig.~\ref{fig:sensitivity} (30 to 500 GHz) is determined by the spin-flop value $B_{\rm SF}\simeq 9.3$~T of the magnetic field in MnF$_2$. We stop our scan just short of it, at $B_0 =9.2$~T. The lower bound at 30 GHz is a conventional choice that allows us to remain above the first Fabry-Pérot anti-resonance of the emitter. At lower frequencies our reach would sit above existing bounds on $g_{ae}$. 

In Fig.~\ref{fig:sensitivity} we show two projections and one theoretical limit. 
Red and purple lines are projections for the amplifier and photon-counting readout, respectively. The red line is obtained with the usual Dicke radiometer equation reproduced for convenience in Section~\ref{app:signal}. The purple line represents the readout based on photon counting, whose 95\% C.L. exclusion sensitivity can be simply obtained from Poisson statistics $N_{\rm sig}/\sqrt{N_b}> 2$, where $N_b = \Gamma_d t_{\rm int}$ and $N_{\rm sig} = \epsilon_{\rm tot} \Gamma_{\rm sig} t_{\rm int}$. Here $t_{\rm int}$ is the  integration time at each frequency that we fix by choosing to spend ten years in total over our whole frequency range. $\epsilon_{\rm tot}\simeq 0.21$ is the total efficiency of the apparatus and is given in Section~\ref{app:apparatus}. It is mainly reduced by the efficiency of the photon counter $\epsilon_{\rm qubit}\simeq 0.35$. The corresponding coupling sensitivity is
\be
g_{ae}^{\rm counting} = \frac{m_e d}{\mu_B \xi_0^2 (S N_s)} \sqrt{\frac{A}{\rho_{\rm DM} \epsilon_{\rm tot} I_\Gamma}} \left(\frac{\Gamma_d}{t_{\rm int}}\right)^{1/4}\, 
\ee 
which is better than the amplifier readout by a factor $g_{ae}^{\rm amp} = g_{ae}^{\rm counting} \left(\frac{\Delta \nu_s}{\Gamma_d}\right)^{1/4}\sqrt{\frac{2 \epsilon_{\rm tot} \w I_\Gamma}{\epsilon_{\rm tot}^{\rm amp}I_P}}$, where $\Delta \nu_s$ is the width of the signal (in our case the axion width) and $\epsilon_{\rm tot}^{\rm amp} \simeq \epsilon_{\rm optics}\simeq 0.6$ the total efficiency of the apparatus with an amplifier readout,  as discussed in Section~\ref{app:apparatus}. The green dotted line represents the best sensitivity achievable with a photon-counting readout and corresponds to $N_{\rm sig} = 3$ (again assuming a 95\% C.L. exclusion).
\begin{figure}[!t]
\includegraphics[width=\linewidth]{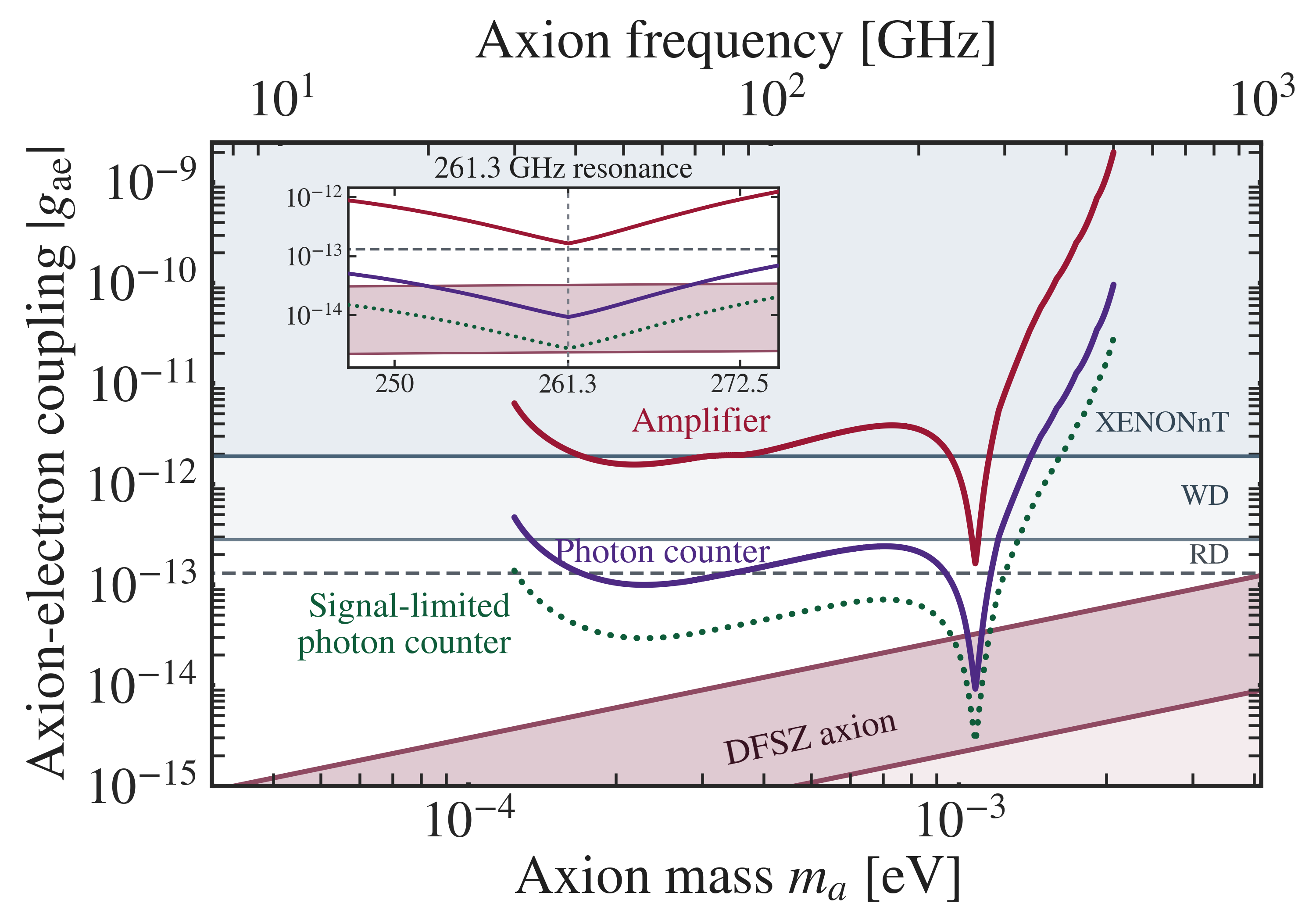}
\caption{Projected reach of a multilayer MnF$_2$ haloscope in the
dimensionless axion--electron coupling $|g_{ae}|$ versus axion mass $m_a$ (bottom axis) and corresponding frequency (top axis). Each slab has area $0.8\,\mathrm{m}^2$ and thickness $d=2\,\mathrm{mm}$. The number of slabs $N$ and the interslab gap is varied subject to the constraint $N\leq 100$ and total material thickness $Nd\leq 1\,\mathrm{m}$. In this calculation we used $\tau=2\,\mu$s and $\Delta B_{\rm max}=1$ mT. The solid red line corresponds to an amplifier readout with $T_{\mathrm{noise}}=7\omega$ for frequencies below $84$ GHz and $4\omega$ otherwise. The solid purple line corresponds to photon counting with dark count rate $\Gamma_d=1.2\,\mathrm{s}^{-1}$ and total detection efficiency $\epsilon_{\mathrm{tot}}=0.21$. The dotted green line corresponds to signal-limited photon counting. Horizontal lines mark the XENONnT~\cite{XENON:2022ltv}, White dwarfs (WD)~\cite{MillerBertolami:2014rka}, and the Red giants (RD) bound~\cite{Capozzi:2020cbu}. The rose shading denotes the QCD axion benchmark region, with the DFSZ band highlighted and the KSVZ benchmark shown at its lower edge. The inset shows the frequency region where our photon counters can probe DFSZ parameter space. 
}
\label{fig:sensitivity}
\end{figure}

For the purple line each step in the scan is $\Delta m_a \simeq 2\pi \times 230$~kHz and is determined by the width of the photon counter. For the red line the optimal scan step is determined by the width of the emitter response, which we find to be between 1 MHz and 10 kHz across our frequency range. The smallest steps should be taken where the magnon $Q_{\rm eff}$ is large, in a small region around $\w_a \simeq 2\pi\times 260$~GHz, in the rest of the curve the width of the response is between 100 kHz and 1 MHz. In Fig.~\ref{fig:sensitivity} we plot the same scan step as for the purple curve to give a first estimate of the sensitivity. A full search would see a slightly better sensitivity off the dip around 260 GHz and a slightly degraded one in the vicinity of the dip. 

The qualitative features of our sensitivity curves can be understood as follows. At $m_a$ just above one meV, $Q_{\rm eff}$ in Eq.~\eqref{qeffective} is maximized and the experiment has its best sensitivity. Going from lower to higher masses, we lose sensitivity due to several effects. The axion de Broglie wavelength becomes comparable to the size of the slabs, reducing the form factor $\mathcal{F}$. At high frequency a fixed plate is many half-waves thick, so absorption per pass grows with frequency. Additionally, in the case of photon counting, the photon rate per unit power decreases as $1/\w$. Going away from the dip in either direction, the magnon linewidth grows as one moves away from $B_0 =0$ at $m_a$ close to one meV. This forces the magnon frequency to be tuned further away from the axion to avoid excessive absorption, which reduces the signal response. At the lowest masses that we consider the sensitivity turns upward due to the Fabry-Pérot anti-resonance mentioned above.

\paragraph{Conclusion ---} We have discussed a proposal that can probe the coupling of axion dark matter to electrons with DFSZ-level sensitivity and cover new parameter space beyond astrophysical bounds. The proposal leverages the high resonant frequencies of the recently discovered phase of altermagnetism. We also introduce a theoretical proposal that could allow experiments that detect photons to operate beyond their standard quantum limit in a broad range of frequencies between tens and hundreds of GHz.

\subsection{Acknowledgments}
The authors thank Asher Berlin for useful discussions and comments on the manuscript. FM acknowledges the French National Research Agency (ANR) under contract $\rm N^o$ ANR-22-CE24-0015 (SACOUMAD). RTD acknowledges ANR grant ANR-23-CE31-0024 EUHiggs for partial support. RTD acknowledges support from the Institute for Advanced Study and an anonymous donor. This work was performed in part using Claude Opus 5.5 and ChatGPT-6.2 Sol. All content is
the responsibility of the authors. %RTD broke the HEP alphabetical order standard to help FM in his career. However, both authors contributed equally.

\bibliographystyle{apsrev4-2}
\bibliography{AxionStudy}

\clearpage
\onecolumngrid
\setcounter{equation}{0}
\setcounter{figure}{0}
\setcounter{table}{0}
\setcounter{section}{0}
\renewcommand{\theequation}{S\arabic{equation}}
\renewcommand{\thefigure}{S\arabic{figure}}
\renewcommand{\thetable}{S\arabic{table}}
\renewcommand{\thesection}{S\arabic{section}}
\setcounter{secnumdepth}{3}

%\appendix
\section*{Supplemental Material}

\section{Dark Matter Velocity Distribution}\label{app:DM}
Here and throughout the main text we use for $f(\mathbf v, t)$ the Standard Halo Model~\cite{PhysRevD.105.035029}
\be
 f(\mathbf v, t) &=& \frac{1}{N_{\rm esc}\,\pi^{3/2} v_0^3}\, e^{-\frac{|\mathbf{v}+\mathbf{v}_E(t)|^2}{v_0^2}}\, \Theta(v_{\rm esc}-|\mathbf v+\mathbf{v}_E(t)|), \nonumber \\
 N_{\rm esc} &=& \operatorname{erf}(z) - \frac{2z}{\sqrt\pi}e^{-z^2},\quad z = \frac{v_{\rm esc}}{v_0}\, , \label{eq:f1}
\ee
where $v_0\simeq220\,\mathrm{km/s}$ sets the characteristic galactic
velocity dispersion~\cite{PhysRevD.99.023012} and 
\be
\mathbf v_E(t) = \mathbf{v}_\odot + \mathbf v_{\rm orb}(t) + \mathbf v_{\rm rot}(t)\, .
\ee
The sun's velocity $|\mathbf{v}_\odot|\simeq 251$~km/s is the largest contribution to $\mathbf v_E(t)$ and introduces a preferred direction in the experiment. The orbital velocity
\be
\mathbf v_{\rm orb}(t) = v_{\rm orb}\left[\boldsymbol\epsilon_1 \cos\omega_{\rm orb}(t-t_1) + \boldsymbol\epsilon_2 \sin\omega_{\rm orb}(t-t_1)\right]\, .
\ee
is of order $v_{\rm orb} \simeq 30$~km/s and introduces an annual modulation $\w_{\rm orb} \simeq 2\pi/{\rm year}$. The fixed vectors $\boldsymbol{\epsilon}_{1,2}$ are given in~\cite{Lee:2013xxa}. The Earth's rotation around its axis is the smallest effect $|\mathbf{v}_{\rm rot}| \lesssim 0.5$~km/s, and it introduces a daily modulation. 

To obtain the result for the signal in the main text, we neglect both small modulations and use
\be
 f(\mathbf v) &=& \frac{1}{N_{\rm esc}\,\pi^{3/2} v_0^3}\, e^{-\frac{|\mathbf{v}+\mathbf{v}_\odot|^2}{v_0^2}}\, \Theta(v_{\rm esc}-|\mathbf v+\mathbf{v}_\odot|)\, . \label{eq:f2}
\ee
The difference between Eqs.~\eqref{eq:f1} and~\eqref{eq:f2} is negligible for the counting experiment that we envision. However, once a signal is found, it is interesting to look for the predicted modulation of dark matter. The anisotropy introduced by $\mathbf{v}_\odot$ is not negligible numerically and can be used as an additional handle against systematic noise sources, as discussed in the main text. 

\section{Apparatus}\label{app:apparatus}
\begin{figure}[!t]
\begin{center}
\includegraphics[width=0.9\textwidth]{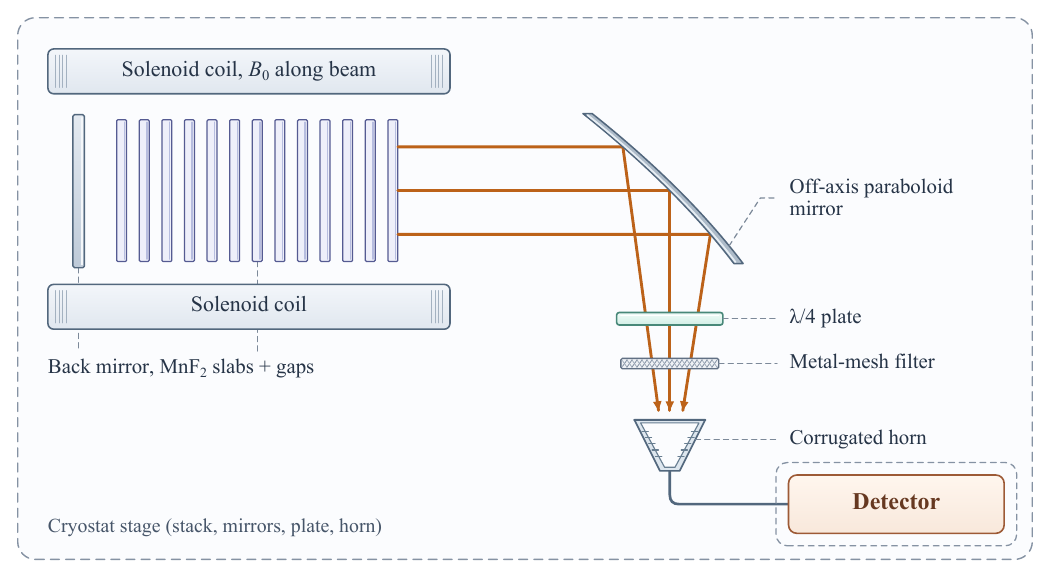}
\caption{Sketch of the proposed optics to move the signal from the multilayer emitter to the readout}
\label{fig:optics}
\end{center}
\end{figure}

As discussed in the main text, a full design of the experimental apparatus is beyond the scope of this first theoretical proposal. It is nevertheless useful to sketch a possible setup that could operate at the highest frequencies we consider and around 260~GHz, where our sensitivity peaks. We consider the configuration shown in Fig.~\ref{fig:optics}, similar to that of MADMAX~\cite{MADMAX2019WhitePaper, MADMAX2019StatusReport}. The emitter (the multilayer setup described in the signal section) radiates a beam in both directions, and a flat mirror placed behind it reflects the backward half forward. The beam exits the magnet bore, and an off-axis focusing mirror further downstream reduces it from the full emitter area onto a sapphire quarter-wave plate followed by a horn, which feeds the receiver. Both the back mirror and the focusing paraboloid mirror can be made of diamond-turned aluminium or OFHC copper. The short wavelength sets the choice of material. Keeping the Ruze losses~\cite{Ruze1966}
\be
R_l=1 - \exp[-(4\pi \sigma_l/\lambda)^2]
\ee
small ($<1\%$) at $\lambda\sim$~mm requires $\sigma_l \sim\mu$m, which these materials readily achieve~\cite{Vukobratovich1998,Toland2003,Kain2023SCALES, Baryshev2001ALMAoptics}. Higher losses could be accepted to reduce the cost of the setup. After the focusing mirror, a sapphire quarter-wave plate converts the circularly polarized light into linearly polarized light. It could be built using the same design that~\cite{Hanany2005,Pisano2006,Savini2006} demonstrated for half-wave plates. Metal-mesh filters placed after the quarter-wave plate shield the apparatus from stray light leaking in from warmer stages. Finally, the horn, either corrugated or spline-profiled, is a standard catalogue part at these frequencies~\cite{ClarricoatsOlver1984, Wylde1984, WyldeMartin1993}. The waveguide linking the horn to the frequency conversion system is also standard and has been mass-produced at our frequencies~\cite{Anferov:2019xrz, Mahieu2012ALMAB7, Kerr2013ALMANA}. We estimate that the optics bringing the signal from the emitter to the receiver have an efficiency of $\epsilon_{\rm optics}\simeq 0.6$. The largest loss comes from coupling the plane waves emitted by the slabs into the finite aperture of the optics, with $\epsilon_{\rm aperture} \lesssim 0.8$. Multiplying the optics efficiency by the receiver efficiency $\epsilon_{\rm qubit}\simeq 0.35$ gives a total detector efficiency of $\epsilon_{\rm tot}\simeq 0.21$. When the readout is performed by an amplifier, demonstrated gains in the frequency range of interest are sufficient to approximate $\epsilon_{\rm tot}^{\rm amp}\simeq \epsilon_{\rm optics}\simeq 0.6$~\cite{Cha2018LNA,Cha2017LNA,Hwang2016Band1,Yagoubov2020Band2,Kerr2014Band36,Asayama2014Band4,Belitsky2018Band5,Hunter2016Receivers,Carpenter2020ALMARoadmap, Kamikura2006Band8}.

\section{Signal Calculation}\label{app:signal}
We can solve Eq.~\eqref{eq:motion} for the magnon mode $c_\nu$ in frequency space as
\be
\tilde c_\nu(\w) = \frac{\tilde\lambda_{\nu T}(\w)}{(\w_{\nu}-\w)-i\kappa_\nu/2}\, ,
\ee
where we recall for convenience the axion source term $\lambda$
\be
\tilde\lambda_{\nu, T}(\w)=\frac{g_{ae}}{2m_e}\sqrt{2N_s S}\,
 \,\xi_{0} \mathcal{F}_{\nu}(\mathbf{k}_a) \tilde a_T(\w)\, .
\ee
The subscript $T$ indicates that we took the Fourier transform in a large ($T\gg 1/\w$), but finite time window of size $T$. For the axion field in Eq.~\eqref{eq:axion_dm} this means (note $\tilde a_T$ is the Fourier transform of $\nabla a \cdot  \mathbf{\hat{S}_\nu}$)
\be
\frac{\tilde a_T(\w)}{\sqrt{T}} &=& \frac{1}{\sqrt{T}}\sum_{v} \sqrt{\Delta v^3 f(v) \rho_{\rm DM}/2}(\vb \cdot \hat{\mathbf{S}}_\nu)e^{i \phi_\vb}\frac{2 \sin([\w-\w_a(v)]T/2)}{\w-\w_a(v)}\, .  \label{eq:axion_w}
\ee
To compute the magnetization induced in the sample by the excited magnon mode we start with
\be
\M_\nu = \frac{2\mu_B}{V}\langle \Sb \rangle\, .
\ee
We recall that in the dilute magnon approximation we have~\cite{Dyson1956Thermodynamic} 
\begin{align}
\begin{array}{ll}
\hat{S}_A^{+} \simeq \sqrt{2 S N} \hat{b}^A, & \hat{S}_A^{-} \simeq \sqrt{2 S N} \hat{b}^{A \dagger}, \\
\hat{S}_B^{+} \simeq \sqrt{2 S N} \hat{b}^{B \dagger}, & \hat{S}_B^{-} \simeq \sqrt{2 S N} \hat{b}^B \, ,
\end{array}
\end{align}
where $A,B$ parametrize the two altermagnet lattices and the superscripts $\pm$ correspond to raising (lowering) operators.
Then the altermagnet eigenmodes can be defined form the Bogoliubov transform
\begin{equation}
\begin{aligned}
\hat b_{\boldsymbol0}^{A}
&=u_0\hat c_{+}-v_0\hat c_{-}^{\dagger},
\\
\hat b_{\boldsymbol0}^{B}
&=u_0\hat c_{-}-v_0\hat c_{+}^{\dagger},
\end{aligned}
\end{equation}
so that
\be
S^+ &=& \hat{S}_A^{+} + \hat{S}_B^{+} = \sqrt{2SN_s}( \hat{b}^A+\hat{b}^{B \dagger})=\sqrt{2SN_s}\xi_0\left(c_{+}+c_{-}^{\dagger}\right)\, . %\\
%S^- &=& (S^+)^\dagger\, .
\ee
Since the superscript $\pm$ for the spin operators denotes raising and lowering operators, we can just compute the expectation value of one between $S^+$ and $S^-$, the other carries no extra information. On the contrary, the choice $\nu=\pm$ is physical as it corresponds to different resonant frequencies and two different circular polarizations. Let us choose $\nu=-$ for concreteness, then
\be
\langle \Sb \rangle = \langle c_-(t)| S^+ |c_-(t)\rangle \e_- = \sqrt{2S N_s} \xi_0 c_-^*(t) \e_-\, , \quad \e_\nu = \e_x + i \nu \e_y\, .
\ee
Finally the magnetization is 
\be
\tilde \M_\nu(\w) = \frac{2\mu_B}{V} \xi_0\sqrt{2 S N_s} \e_\nu \tilde c_\nu(\w)\, .
\ee
Now consider a slab centered at $z=0$ with end surfaces at $z=\pm d/2$. Imagine that the transverse dimensions that define the area of the slab $A$ are much bigger than the thickness $d$. Then we can treat the EM fields as plane waves. We want to know what comes out of the slab if a magnonic mode is excited.

As discussed in~\cite{Berlin:2023ubt}, we can treat the circular polarizations of the generated electric field separately. These polarizations have amplitudes
\begin{equation}
\mathbf{E}^{\pm} = e^{-i \w t} \times
\begin{cases}
-\mathbf{E}^{\pm}_{\rm sig}\, e^{-i \w z} & z < -d/2, \\[2pt]
\mathbf{E}^{\pm}_{\rm in}\, \sin(n \w z) & -d/2 < z < d/2, \\[2pt]
\mathbf{E}^{\pm}_{\rm sig}\, e^{i \w z} & z > d/2 \, ,
\end{cases}
\end{equation}
where we used the fact that the magnetization current, and hence the field, is antisymmetric about $d = 0$. At $z = d/2$, $E^{\pm}$ is continuous while $B^{\pm}/\mu_{\pm}$ jumps by $M_\pm$, giving
\begin{align}
\mathbf{E}^{\pm}_{\rm in}\, \sin(n_{\pm} \w d/2) &= \mathbf{E}^{\pm}_{\rm sig}\, e^{i \w d/2} \\
-\frac{i n_{\pm}}{\mu_{\pm}}\, \mathbf{E}^{\pm}_{\rm in}\, \cos(n_{\pm} \w d/2) &= \mathbf{E}^{\pm}_{\rm sig}\, e^{i \w d/2} + \mathbf{M}_{\pm} \, . 
\end{align}
Solving these the above equations, we obtain the relation between signal electric field and magnetization quoted in the main text
\be
\E^\nu_{\rm sig}
= -\,\frac{\mu_{\nu}\,\mathbf{M}_{\nu} e^{-i \w d/2}}{\mu_{\nu} + i\, n_{\nu} \cot\!\left(n_{\nu} \w d/2\right)} \, . 
\ee
It is useful to make contact with the notation of~\cite{Berlin:2023ubt} to make comparisons easier and also to write the permeability $\mu_\nu$ that we need to compute signal electric field. We can use
\be
\mathbf{M}_{\nu} = (1-\mu_\nu^{-1}) \B_\nu = \frac{\chi_\nu}{\mu_\nu}\B_\nu=  \frac{\chi_\nu}{\sqrt{2}\mu_\nu} \frac{g_{ae}}{e}\nabla a\, . \label{eq:MvsB}
\ee
From Eq.~\eqref{eq:MvsB} and the solution of Eq.~\eqref{eq:motion} in frequency space we can read off $\chi_\nu$ and $\mu_\nu$. Using that all vectors are parallel
\be
\mu_\nu = \frac{B_\nu}{B_\nu- M_\nu}\, , \quad \chi_\nu = \frac{M_\nu}{B_\nu-M_\nu}\, .
\ee
Then we can start with
\be
\frac{M_\nu}{B_\nu}= \frac{\w_M}{(\w_\nu-\w)-i\kappa_\nu/2} \, , \quad \w_M \equiv \xi_0^2 \mathcal{F}_\nu(\mathbf{k}_a) \frac{4\mu_B^2}{V}N_s S\, ,
\ee
and finally
\be
\mu_- = \frac{\w-\w_\nu+i \kappa_\nu/2}{\w-\w_\nu+\w_M+i \kappa_\nu/2}\, , \quad \chi_- = -\frac{\w_M}{\w-\w_H+i \frac{\kappa_-}{2}}\, .
\ee
 This coincides with~\cite{Berlin:2023ubt} for $\w=m_a$ and $\w_\nu = \w_B$, $\w_H=\w_B-\w_M$. The only difference is in the widths because we used two different phenomenological models to parametrize dissipation. In their work the terms proportional to $i$ in $\mu_-$ are different from each other and generate a small complex term in the numerator of $\chi_-$. If we wanted to reproduce their result exactly we would make the source term complex
 \be
 \lambda \to \lambda(1-i\alpha)
 \ee
 to reproduce the effects of their damping torque term $\alpha \M \times (\M \times \mathbf{H})$. Finally, the signal power emitted by a stack of $N$ slabs is~\footnote{We note that $P_{\rm sig}$ as written here is the time average of $\text{Re}[\E^\nu e^{i\w t}]$, but $\hat \E^\nu = \e_x + i \nu \e_y$. The $1/2$ from the time average and the factor of $2$ from the two basis vectors $\e_{x,y}$ cancel.} 
\be
P_{\rm sig} = \langle |\Gamma_N \E^\nu_{\rm sig}|^2 \rangle A\, , \label{eq:Psigdef}
\ee
where $\Gamma_N$ can be computed recursively from Eq.~\eqref{eq:rec-Gamma} and in the ideal case $\Gamma_N = N$. The $\langle \cdot \rangle$ stand for an average over time and an ensemble average over $\phi_{\mathbf{v}}$. The time average allows us to take the infinite time limit of the Fourier transforms without singularities
\be
\langle |\Gamma_N \E^\nu_{\rm sig}|^2 \rangle 
&=&  \lim_{T\to\infty}\int \frac{d\w}{2\pi} |\Gamma_N(\w)|^2 \frac{|\mu_\nu(\w)|^2}{|\mu_{\nu}(\w) + i\, n_{\nu}(\w) \cot\!\left(n_{\nu}(\w) \w d/2\right)|^2} \frac{8\mu_B^2}{V^2} \xi_0^2 S N \frac{\langle |\lambda_\nu(\w)|^2/T\rangle}{(\w-\w_\nu)^2+\kappa^2/4} \, .
\ee
We can then use
\be
\langle e^{i(\phi_\vb-\phi_{\vb^\prime})}\rangle = \delta_{\vb,\vb^\prime}\, ,
\ee
and
\be
\lim_{T\to\infty} \frac{(2 \sin([\w-\w_a(v)]T/2))^2}{T(\w-\w_a(v))^2} = 2\pi \delta(\w-\w_a(v))\, ,
\ee
to finally obtain
\be
P_{\rm sig}&=& 2\frac{g_{ae}^2}{m_e^2}\frac{\mu_B^2 A}{V^2} \xi_0^4 (S N_s)^2\, \rho_{\rm DM} \nn \times \int d^3 v \frac{|\Gamma_N|^2 |\mu_\nu|^2 f(\mathbf{v}) |\vb \cdot \hat{\mathbf{S}}_\nu|^2 |\mathcal{F}_{\nu}(m_a \mathbf{v})|^2}{|\mu_{\nu} + i\, n_{\nu} \cot\!\left(n_{\nu} \w_a(v) d/2\right)|^2[(\w_a(v)-\w_\nu)^2+\kappa^2/4]}\, . \nn \\
&\equiv& 2\frac{g_{ae}^2}{m_e^2}\frac{\mu_B^2 A}{V^2} \xi_0^4 (S N_s)^2\, \rho_{\rm DM}  I_P\, . \label{PsigSupp}
\ee
The rate of signal photons, relevant to the photon-counting readout, is simply
\be
\Gamma_{\rm sig} &=& 2\frac{g_{ae}^2}{m_e^2}\frac{\mu_B^2 A}{V^2} \xi_0^4 (S N_s)^2\, \rho_{\rm DM} \nn \times \int d^3 v \frac{|\Gamma_N|^2 |\mu_\nu|^2 f(\mathbf{v}) |\vb \cdot \hat{\mathbf{S}}_\nu|^2 |\mathcal{F}_{\nu}(m_a \mathbf{v})|^2}{\w_a(v)|\mu_{\nu} + i\, n_{\nu} \cot\!\left(n_{\nu} \w_a(v) d/2\right)|^2[(\w_a(v)-\w_\nu)^2+\kappa^2/4]}\, . \nn \\
&\equiv& 2\frac{g_{ae}^2}{m_e^2}\frac{\mu_B^2 A}{V^2} \xi_0^4 (S N_s)^2\, \rho_{\rm DM}  I_\Gamma \label{eq:Gammasig}
\ee
To improve readability we have suppressed the dependence on $\w_a(v)$ inside the integral, but $\Gamma_N, n_\nu, \mu_\nu$ depend on it. The two separate readouts lead to two different ways of computing the sensitivity. For most of our frequencies the axion is the narrowest element of our readout chain, as we fix the width of the converter signal mode to $\kappa_a\simeq 130$~MHz, as explained in Section~\ref{app:conversion}, and the photon counter has a width $\kappa_s/2\pi = 230$~KHz (see Section~\ref{app:apparatus}). However, the largest axion width in our scan range is about 500~KHz. Therefore, when relevant, we model the finite width of our counter as a Lorentzian response and replace $I_\Gamma$ in Eq.~\eqref{eq:Gammasig} with
\be
I_\Gamma^\prime = \int d^3 v \frac{|\Gamma_N|^2 |\mu_\nu|^2 f(\mathbf{v}) |\vb \cdot \hat{\mathbf{S}}_\nu|^2|\mathcal{F}_{\nu}(m_a \mathbf{v})|^2}{\w_a(v)|\mu_{\nu} + i\, n_{\nu} \cot\!\left(n_{\nu} \w_a(v) d/2\right)|^2[(\w_a(v)-\w_\nu)^2+\kappa^2/4]}\frac{\kappa_s^2/4}{(\w_s-\w_a(v))^2+\kappa_s^2/4}\, , \label{eq:finiteKs}
\ee
where $\w_s=11.7$~GHz for our counter of choice described in the main text and in Section~\ref{app:apparatus}. Here and in Eq.~\eqref{eq:Gammasig} $\w_a$ is the converted axion frequency, i.e. $\w_a-2\w_p$.
\paragraph{Photon Counter---}The signal counts are
\be
N_{\rm sig} = \epsilon_{\rm tot}\Gamma_{\rm sig} t_{\rm int}\, ,
\ee
with $\epsilon_{\rm tot}$ given in Section~\ref{app:apparatus}. The background counts are $N_b=\Gamma_d t_{\rm int}$, for $N_b\gg N_{\rm sig}$, 95\% C.L. exclusion is given by
\be
\frac{N_{\rm sig}}{\sqrt{N_b}} > 2\, ,
\ee
which gives
\be
g_{ae}^{\rm counting} = \frac{m_e d}{\mu_B \xi_0^2 (S N_s)} \sqrt{\frac{A}{\rho_{\rm DM} \epsilon_{\rm tot} I_\Gamma}} \left(\frac{\Gamma_d}{t_{\rm int}}\right)^{1/4}\, .
\ee 
If we want also the best possible photon counting result, we imagine to be signal limited
\be
N_{\rm sig} \geq 3
\ee
for a 95\% C.L. exclusion. Then
\be
g_{ae}^{\text{signal limited}} = g_{ae}^{\rm counting} \sqrt{\frac{3}{2}}\left(\frac{1}{\Gamma_d t_{\rm int}}\right)^{1/4}\, .
\ee
 
\paragraph{Amplifier---}In this case the 95\% C.L. exclusion is given by
\be
\sqrt{t_{\rm int} \int \frac{d\w}{2\pi}\frac{S_{\rm sig}^2(\w)}{S_{\rm noise}^2(\w)}}\simeq 1\, .
\ee
We take $S_{\rm noise}(\w)=4\w$ at our highest frequencies and $S_{\rm noise}(\w)=7\w$ below 84 GHz, as discussed in the main text. To make our life easier we notice that for $P_{\rm sig}$ constant over and interval $\Delta \nu_s$ we have
\be
{\rm SNR} \simeq  \frac{\epsilon_{\rm tot}^{\rm amp}P_{\rm sig}}{S_{\rm noise}(\w)}\sqrt{\frac{t_{\rm int}}{\Delta \nu_s}}\, ,
\ee
the celebrated Dicke radiometer equation, where we have added the total efficiency of amplifier times optics, which we estimate to be $\epsilon_{\rm tot}^{\rm amp} \simeq \epsilon_{\rm optics}\simeq 0.6$ in Section~\ref{app:apparatus}. In this case we get
\be
g_{ae}^{\rm amp} = g_{ae}^{\rm counting} \left(\frac{\Delta \nu_s}{\Gamma_d}\right)^{1/4}\sqrt{\frac{2 \epsilon_{\rm tot} \w I_\Gamma}{\epsilon_{\rm tot}^{\rm amp} I_P}}\, ,
\ee
where $\w \gg \Delta \w_{\rm sig}$ is taken at the center of the $\Delta \w_{\rm sig}$ interval.

%%%%%%%%%%%%%%%%%%%%%%%%%%%%%%%%%
\section{Transmission and Reflection in a Multilayer Experiment}\label{app:transmission}
In this Section we compute the function $\Gamma_N(\w)\equiv E_{\rm tot}/E_1$ that gives the total signal electric field $E_{\rm tot}$ in terms of the field emitted by a single slab $E_1$, for an experiment with $N$ slabs of material of thickness $d$ and area $A$ (with both dimensions of $A$ much larger than $d$) separated by vacuum gaps.

First of all let us define the transmission and reflection coefficients of each slab as
\be
t \equiv \frac{E_t}{E_I}\, , \quad r \equiv \frac{E_r}{E_I}\, ,
\ee
where $E_I$ is the incident electric field and $E_{t(r)}$ is the transmitted (reflected field). Note that $t$ and $r$ are the coefficients of the whole slab not of a single interface, so they include the effect of the wave arriving from the left to the first vacuum-slab interface, propagating in the slab and then coming out of the opposite face. We take time dependence $e^{-i\omega t}$ and $k=\omega/c$. For a plane wave $\propto e^{i(nkz-\omega t)}$ in a medium with permittivity $\varepsilon$ and permeability $\mu$, Faraday's law $\partial_z E=i\omega\mu\mu_0 H$ gives
\begin{equation}
Z_0H=\pm\frac{n}{\mu}\,E\equiv \pm Y E,\qquad n=\sqrt{\varepsilon\mu},\qquad Y\equiv\frac{n}{\mu},
\label{eq:slab-Y}
\end{equation}
with $Y=1$ in vacuum. We write $G\equiv Z_0H$ for the tangential magnetic field, so that a forward wave has $G=+YE$ and a backward wave $G=-YE$. In the absence of sources, $E$ and $G$ are continuous at every interface. The slab occupies $0<z<d$, and we define
\begin{equation}
\delta\equiv nkd,\qquad u\equiv e^{i\delta}.
\end{equation}
For a unit wave incident from the left of the slab,
\begin{align}
z<0:&\quad E=e^{ikz}+r\,e^{-ikz}, && G=e^{ikz}-r\,e^{-ikz},\nonumber\\
0<z<d:&\quad E=A\,e^{inkz}+B\,e^{-inkz}, && G=Y\big(A\,e^{inkz}-B\,e^{-inkz}\big),\\
z>d:&\quad E=t\,e^{ik(z-d)}, && G=t\,e^{ik(z-d)},\nonumber
\end{align}
where $t$ is referenced to the right face and $r$ to the left face. Imposing continuity of the fields at the boundary we obtain at $z=d$,
\begin{equation}
Au+\frac{B}{u}=t,\qquad Y\Big(Au-\frac{B}{u}\Big)=t
\quad\Longrightarrow\quad
A=\frac{t\,(Y+1)}{2Yu},\qquad B=\frac{t\,u\,(Y-1)}{2Y}.
\label{eq:slab-AB}
\end{equation}
At $z=0$,
\begin{equation}
1+r=A+B,\qquad 1-r=Y(A-B).
\label{eq:slab-z0}
\end{equation}
Adding the two relations in Eq.~\eqref{eq:slab-z0} gives $2=A(1+Y)+B(1-Y)$. Inserting Eq.~\eqref{eq:slab-AB},
\begin{equation}
2=\frac{t}{2Y}\left[\frac{(Y+1)^2}{u}-(Y-1)^2u\right]
\quad\Longrightarrow\quad
t=\frac{4Yu}{(Y+1)^2-(Y-1)^2u^2}.
\end{equation}
Since $1/u-u=-2i\sin\delta$ and $1/u+u=2\cos\delta$, if we divide numerator and denominator by $4Y u$ we obtain
\begin{equation}
\,t=\frac{1}{\cos\delta-\frac{i}{2}\left(Y+\frac{1}{Y}\right)\sin\delta}\,
\label{eq:slab-t}
\end{equation}
Subtracting the two relations in Eq.~\eqref{eq:slab-z0} gives $2r=A(1-Y)+B(1+Y)$, hence
\begin{equation}
2r=\frac{t\,(Y^2-1)}{2Y}\left(u-\frac1u\right)
\quad\Longrightarrow\quad
\,r=\frac{i}{2}\left(Y-\frac{1}{Y}\right)\sin\delta\;t\,
\label{eq:slab-r}
\end{equation}
\paragraph{Axion-induced emission---}The axion-wind magnetization $M_a=(\chi/\mu)\,B_{\rm eff}$  is uniform inside the slab and produces opposite surface currents on the two faces. In units of $B_{\rm eff}/2$, $G$ therefore jumps by $+M$ at $z=0$ and by $-M$ at $z=d$, with $M\equiv\chi/\mu$. Both the geometry and the source are antisymmetric under $z\to d-z$, so $E(z)=A\big(e^{inkz}-u\,e^{-inkz}\big)$ inside the slab, and the outgoing amplitudes satisfy $E_R^{(1)}=-E_L^{(1)}$. At $z=0$, continuity of $E$ gives $E_L^{(1)}=A(1-u)$, and the jump in $G$ gives $YA(1+u)+E_L^{(1)}=M$. Using $(1-u)/(1+u)=-i\tan(\delta/2)$,
\begin{equation}
E_L^{(1)}=-E_R^{(1)}=\frac{M(1-u)}{Y(1+u)+(1-u)}=\frac{M}{1+iY\cot(\delta/2)}
=\frac{\chi}{\mu+in\cot(\delta/2)},
\label{eq:slab-emission}
\end{equation}
which reproduces Eq.~(36) of~\cite{Berlin:2023ubt}.

\paragraph{Multilayer Stack---}We describe any block (a slab, a gap, or a sub-stack) by its outgoing waves $(b_L,b_R)$ as functions of the incoming waves $(a_L,a_R)$,
\begin{equation}
b_L=r_L\,a_L+t\,a_R+e_L,\qquad b_R=t\,a_L+r_R\,a_R+e_R,
\label{eq:rec-block}
\end{equation}
where reciprocity gives the same $t$ in both directions, and $e_{L,R}$ are the amplitudes the block emits, referenced to its outer faces. For a single slab, Eqs.~\eqref{eq:slab-t}, \eqref{eq:slab-r} and the fact that the axion-wind magnetization is uniform inside the slab and produces opposite surface currents on the two faces give
\begin{equation}
r_L=r_R=r,\qquad e_R=E_1\equiv E_R^{(1)},\qquad e_L=-E_1 .
\end{equation}
A vacuum gap of width $s$ has $r_L=r_R=0$, no source, and transmission $g\equiv e^{iks}$.
Let the first $n-1$ slabs emit $E^{(n-1)}$ to the right, referenced to their last face, and let $\rho_{n-1}$ be their reflection coefficient seen from the right. We append a gap and slab $n$. With no external input, the field in the gap is fixed by two unknowns: the right-going amplitude $x$ at the right face of the old stack, and the left-going amplitude $y$ at the left face of slab $n$. They satisfy
\begin{align}
x&=\rho_{n-1}\,(g\,y)+E^{(n-1)}, \label{eq:rec-x}\\
y&=r\,(g\,x)-E_1, \label{eq:rec-y}\\
E^{(n)}&=t\,(g\,x)+E_1 . \label{eq:rec-out}
\end{align}
Eq.~\eqref{eq:rec-x}: $y$ crosses the gap and is reflected by the old stack, which also emits. Eq.~\eqref{eq:rec-y}: $x$ crosses the gap and is reflected by slab $n$, which also emits to the left. Eq.~\eqref{eq:rec-out}: $x$ is transmitted through slab $n$, which also emits to the right. Inserting Eq.~\eqref{eq:rec-y} into Eq.~\eqref{eq:rec-x},
\begin{equation}
x\left(1-g^2r\,\rho_{n-1}\right)=E^{(n-1)}-g\,\rho_{n-1}E_1 .
\end{equation}
Substituting into Eq.~\eqref{eq:rec-out} and defining the stack gain $\Gamma_n\equiv E^{(n)}/E_1$,
\begin{equation}
\;\Gamma_n=1+\frac{g\,t\,\big(\Gamma_{n-1}-g\,\rho_{n-1}\big)}{1-g^2r\,\rho_{n-1}}\;,\qquad \Gamma_1=1 .
\label{eq:rec-Gamma}
\end{equation}
The denominator is the geometric sum $\sum_{m\ge0}(g^2r\rho_{n-1})^m$ over bounces between slab $n$ and the old stack. The term $-g\rho_{n-1}$ is the left-going emission of slab $n$, sent back to the right by the old stack.
To compute $\rho$, send a unit wave in from the right with all sources off. Slab $n$ reflects $r$ and transmits $t$. The transmitted part then bounces between slab $n$ and the old stack:
\begin{equation}
y=t+r\,g\,x,\qquad x=\rho_{n-1}\,g\,y,\qquad \rho_n=r+t\,g\,x ,
\end{equation}
which gives
\begin{equation}
\;\rho_n=r+\frac{g^2t^2\rho_{n-1}}{1-g^2r\,\rho_{n-1}}\;,\qquad \rho_1=r .
\label{eq:rec-rho}
\end{equation}
Eqs.~\eqref{eq:rec-Gamma}--\eqref{eq:rec-rho} are exact, include all multiple reflections, and hold for lossy slabs, i.e.\ complex $n$, $\mu$, $Y$, $t$, $r$. In practice when computing our sensitivity curves we always include the imaginary part of $n$ in $r$ and $t$. The field leaving the stack on the detector side and the corresponding power are
\begin{equation}
E_{\rm out}=\Gamma_N\,E_1\, \,e^{i(kz-\omega t)},\qquad
P=\frac12\,\big|\Gamma_N E_1\big|^2 A .
\label{eq:rec-Eout}
\end{equation}
Note that this is consistent with Eq.~\eqref{eq:Psigdef} as it does not contain explicitly a time average, but just the resulting factor of $1/2$.
From the above general result we can reproduce the ideal case $E^{(N)}=N E_1$ in a specific limit. For $r=0$, all $\rho_n$ vanish and Eq.~\eqref{eq:rec-Gamma} reduces to $\Gamma_n=1+g\,t\,\Gamma_{n-1}$, hence
\begin{equation}
\Gamma_N=\sum_{j=0}^{N-1}(g\,t)^j=\frac{1-(g\,t)^N}{1-g\,t}.
\label{eq:rec-geometric}
\end{equation}
With phase-matched gaps, $ks=-\arg t\pmod{2\pi}$, we have $g\,t=|t|$ and $\Gamma_N=(1-|t|^N)/(1-|t|)$. This saturates at $N_{\rm eff}=1/(1-|t|)$ for $r=0$ once $N\gg N_{\rm eff}$.

\paragraph{Ideal stack---}For lossless half-wave slabs ($\delta=\pi$), Eqs.~\eqref{eq:slab-t}--\eqref{eq:slab-r} give $t=-1$ and $r=0$. Half-wave gaps ($s=\lambda/2$) give $g=-1$. Then $g\,t=1$, Eq.~\eqref{eq:rec-geometric} gives $\Gamma_N=N$.

%%%%%%%%%%%%%%%%%%%%%%%%%%%%%%%%%
\subsubsection{Absorption Heuristics} \label{sec:absorption}

We now ask when the stack output satisfies $E^{(N)}\simeq N E_1$ in the presence of absorption in the slabs. We take the gaps to be phase-matched. The only non-ideality is a small $\mathrm{Im}\,n$. At a Fabry--P\'erot resonance of the slab, $\mathrm{Re}\,n\,k\,d=(2j+1)\pi$ with $j\in\mathbb{Z}$. Then we can write $\delta=\pi+i\alpha$, with
\begin{equation}
\alpha\equiv kd\,\mathrm{Im}\,n=\pi\,\frac{\mathrm{Im}\,n}{\mathrm{Re}\,n}.
\label{eq:loss-alpha}
\end{equation}
Then $\cos\delta=-\cosh\alpha$ and $\sin\delta=-i\sinh\alpha$. Inserting these into Eqs.~\eqref{eq:slab-t}--\eqref{eq:slab-r} and keeping first order in $\alpha$ ($\mathrm{Im}\,Y=O(\alpha)$ only enters at second order),
\begin{align}
t&=-\frac{1}{\cosh\alpha+\frac12\left(Y+\frac1Y\right)\sinh\alpha}\simeq-\left[1-\frac{\alpha}{2}\left(Y+\frac1Y\right)\right],
\label{eq:loss-t}\\
r&=\frac12\left(Y-\frac1Y\right)\sinh\alpha\;t\simeq-\frac{\alpha}{2}\left(Y-\frac1Y\right).
\label{eq:loss-r}
\end{align}
Loss therefore does two things to each slab. It reduces $|t|$, by the single-pass loss $\alpha$ enhanced by the internal Fabry--P\'erot factor $(Y+1/Y)/2$. It also makes $r$ nonzero at first order in $\alpha$.
Choosing $ks=-\arg t=\pi$, i.e.\ $g=-1$ and $s=\lambda/2$, gives
\begin{equation}
g\,t=1-a,\quad a\equiv\frac{\alpha}{2}\left(Y+\frac1Y\right);
\qquad
g\,r=b,\quad b\equiv\frac{\alpha}{2}\left(Y-\frac1Y\right),
\label{eq:loss-ab}
\end{equation}
with $a$ and $b$ both real.
Define $\sigma_n\equiv g\rho_n$. Multiplying Eq.~\eqref{eq:rec-rho} by $g$,
\begin{equation}
\sigma_n=b+\frac{(1-a)^2\,\sigma_{n-1}}{1-b\,\sigma_{n-1}}\simeq b+\sigma_{n-1}
\quad\Longrightarrow\quad
\sigma_n\simeq n\,b ,
\end{equation}
so the reflection of the first $n$ slabs grows linearly with $n$. Eq.~\eqref{eq:rec-Gamma} reads
\begin{equation}
\Gamma_n=1+\frac{(1-a)\big(\Gamma_{n-1}-\sigma_{n-1}\big)}{1-b\,\sigma_{n-1}} .
\end{equation}
To first order,
\begin{equation}
\Gamma_n\simeq\Gamma_{n-1}+1-(a+b)(n-1).
\end{equation}
Since $a+b=\alpha Y$, then we have
\begin{equation}
\;\Gamma_N\simeq N\left[1-\frac12\,(N-1)\,\alpha\,Y\right]\;
\label{eq:loss-Gamma}
\end{equation}
The two corrections have a direct physical meaning. The term $a$ is absorption of the forward-going signal, including the internal-bounce enhancement. The term $b$ comes from reflection: the left-going emission of each slab is reflected forward by the slabs before it. For $Y>1$ this reflected wave is out of phase and reduces the output; for $Y<1$ it is in phase and partly compensates the absorption. At half-wave, $Y=n/\mu=\varepsilon/n\simeq\varepsilon/\mathrm{Re}\,n$. Requiring $\tfrac12(N-1)\alpha Y\ll1$ gives
\begin{equation}
\;\mathrm{Im}\,n\ll\frac{2\,(\mathrm{Re}\,n)^2}{\pi\,\varepsilon\,(N-1)}\;
\qquad\Longleftrightarrow\qquad
N\ll N_*\equiv\frac{2\,\mathrm{Re}\,n}{\varepsilon}\cdot\frac{\mathrm{Re}\,n}{\pi\,\mathrm{Im}\,n},
\label{eq:loss-condition}
\end{equation}
and the corresponding power deficit is $1-P/P_{\rm ideal}\simeq(N-1)\,\alpha Y$.

Eq.~(42) of~\cite{Berlin:2023ubt}, $N\le\mathrm{Re}\,n/(\pi\,\mathrm{Im}\,n)=1/\alpha$, follows from single-pass absorption. The exact first-order result replaces $1/\alpha$ by $2/(\alpha Y)$. On the $\mu<1$ branch, where $Y=\varepsilon/n\approx5$, the condition is about $2.5$ times stricter. On the $\mu>1$ branch, where $Y\lesssim1.5$, it is looser. For a slab of arbitrary thickness the single-pass loss is
\begin{equation}
\alpha = k\,d\,\mathrm{Im}\,n\,,
\end{equation}
and the half-wave value $\alpha=\pi\,\mathrm{Im}\,n/\mathrm{Re}\,n$ used above is the special case $\mathrm{Re}\,n\,k\,d=\pi$. At a Fabry--P\'erot resonance of the slab, $\mathrm{Re}\,n\,k\,d=(2j+1)\pi$ with $j\in\mathbb{Z}$, Eqs.~\eqref{eq:loss-r} to~\eqref{eq:loss-Gamma} hold with this $\alpha$, so that
\begin{equation}
\Gamma_N \simeq N\left[1-\frac{1}{2}(N-1)\,\alpha\, Y\right],
\qquad
N_* = \frac{2}{\alpha Y}\,.
\end{equation}
Away from these resonances the slab is reflective, $|r|=\mathcal{O}(1)$, and the stack behaves as an open cavity. In this case multiple reflections can give $|\Gamma_N|>N$, over a bandwidth set by losses and out-coupling, consistently with the area law. A bound valid in both regimes follows from the single-slab absorption
\begin{equation}
A_s \equiv 1-|t|^2-|r|^2\,,
\end{equation}
computed from Eqs.~\eqref{eq:slab-t} and~\eqref{eq:slab-r} with complex $n$. Since a photon survives on average about $1/A_s$ slab crossings,
\begin{equation}
|\Gamma_N| \lesssim \frac{2}{A_s}\,.
\end{equation}
At a Fabry--P\'erot resonance $A_s\simeq \alpha\,(Y+1/Y)$, which reproduces $N_*$ up to $\mathcal{O}(1)$ factors. We have verified numerically that this bound holds for the configurations used in Fig.~2. In all sensitivity curves $\Gamma_N$ is computed from the exact recursion with complex $n$ entering $\delta=n\,k\,d$, so that absorption is included through $t$ and $r$, and no separate cap on $N$ is imposed. When computing sensitivities we include in $\mathrm{Im}\,n$ only the imaginary part of $\mu$. A dielectric loss tangent (i.e. the imaginary part of $\epsilon$) adds a component to $\mathrm{Im}\,n$, but we find this effect to be subdominant for MnF$_2$~\cite{Schleck_2010}.

%%%%%%%%%%%%%%%%%%%%%%%%%%%%%%%%%
\subsubsection{Machining and Alignment Tolerances}\label{sec:tolerances}
Here instead of a detailed calculation we are going to give some heuristics. For most frequencies the optimal sensitivity is achieved by making $\cot(n k d/2)$ small, i.e. sitting near $r\simeq 0$ where each slab is transparent. We achieve this by tuning the external $B$-field which changes the value of $\w_\nu$ and $n$ (see Eq.~\eqref{eq:mu_nu}). A thickness error $\delta d$ gives, by expanding Eq.~\eqref{eq:slab-r},
\be
r\simeq \frac{i}{2}\left(Y-\frac{1}{Y}\right) n k \delta d \simeq \frac{\varepsilon}{2} k \delta d\, ,
\ee
so that part of the signal is reflected, leading to a reduction in signal power
\be
\frac{\Delta P}{P}\simeq N |r|^2 \rightarrow \delta d \lesssim \frac{\lambda}{\pi \varepsilon} \sqrt{\frac{\Delta P}{N P}} \lesssim 4~\mu{\rm m} \frac{500\;{\rm GHz}}{\w}\sqrt{\frac{40}{N}}\sqrt{\frac{\Delta P}{P}}\, .
\ee
Multiple reflections average out if the thickness errors are random.
Note that this heuristic is valid if $\epsilon \gg \mu, 1$ and fails for $\epsilon =\mu$. However the parametric form of the results remains the same as long as $\epsilon \gtrsim 1$. The reason is the following. Naively one would expect $\lambda/n$ to matter. However, a half-wave slab whose admittance differs from vacuum $Y = n/\mu \neq 1$ is a small Fabry-Perot cavity, and the light bounces inside it about $(Y + 1/Y)/2$ times. Each bounce picks up the phase error again, so the effective error is $n(Y+1/Y)/2k \delta d$. Using $nY = \epsilon$ and $n/Y=\mu$, that equals $(\epsilon + \mu)/2 k \delta d$, which is about $\epsilon k \delta d/2$ when $\mu \ll \epsilon$. That is why $\lambda/\epsilon$ appears. Only for an impedance-matched slab, $Y = 1$, where the faces don't reflect and the wave crosses once. Then $(Y+1/Y)/2=1$. But $Y=1$ means $\mu = \epsilon$, so $n=\epsilon$ anyway. For similar random position error $\delta x_k$ of slab $k$, the result is even simpler
\be
\frac{E_{\rm out}}{E_1} = \sum_k e^{i k \delta x_k}\, ,
\ee
and with independent errors
\be
\frac{\Delta P}{P} \simeq (k \delta x)^2 \rightarrow \delta x \lesssim \frac{\lambda}{2\pi}\sqrt{\frac{\Delta P}{P}} \simeq 100~\mu{\rm m}\frac{500\;{\rm GHz}}{\w}\sqrt{\frac{\Delta P}{P}} \, .
\ee
This is because each slab contributes $1/N$ to the total field, hence $N$ errors sum to one.

%%%%%%%%%%%%%%%%%%%%%%%%%%%%%%%%%
\section{Frequency Conversion}\label{app:conversion}
\subsection{Hamiltonian}
We follow the proposal in~\cite{Pechal2017}. We use the same setup, but a different four-wave mixing coupling to down-convert the mm-wave signal to a microwave output. We envision to use a kinetic inductor, i.e. a weakly nonlinear element approximately described by the Hamiltonian
\be
H_{\rm KI} = \frac{\phi^2}{2L}-\frac{\phi^4}{4 L^3 I_*^2}\, . \label{eq:KI}
\ee
This can be realized as a thin wire made of niobium nitride (NbN) or niobium titanium nitride (NbTiN). In the above Eq. $I_*$ is the cross-over current~\cite{Vissers_2015}, $\phi$ is the flux difference across the inductor, and $L$ the low-current inductance of the wire. We include the $\phi^2$ term in the free Hamiltonian of the circuit that we built to have (after diagonalization) a signal mode $a$ (for us typically a high-frequency mm-wave mode) which couples strongly to the signal emitted by the multilayer apparatus, a converted mode $b$ (our 11.7 GHz mode that will be fed into the receiver) and a pump mode $c$. We can then write the operator $\phi$ as a combination of the ladder operators $a,b,c$ of the three relevant modes: $\phi = \phi_a(a+a^{\dagger}) + \phi_b(b+b^{\dagger})+\phi_c(c+c^{\dagger})$. To study the effect of the $\phi^4$ term we perform the rotating wave approximation and retain only terms that conserve energy. After putting the result in normal order and pumping mode $c\to c+\sqrt{n_p}$ the leading term for $n_p\gg 1$ that survives is $ab^{\dagger}c^\dagger c^\dagger+\mathrm{h.c.}$. After $c\to c+\sqrt{n_p}$ it gives the desired frequency-conversion interactio, $g_0 n_p (a^{\dagger}b+b^{\dagger}a)$, where the coupling strength is
\begin{equation}\label{eq_coupling}
  g_0 = -\frac{3\phi_a\phi_b\phi_c^2}{L^3 I_{*}^2}.
\end{equation}
The system can then be described by the frequency-conversion Hamiltonian in the main text
\begin{equation}
H_{\rm conv}=\omega_a  a^\dagger a+\omega_b b^\dagger b+g\big( a b^\dagger+{\rm h.c.}\big)\, . \label{eq:conv}
\end{equation}
There is a general upper bound on $g$ obtained in~\cite{Pechal2017} given by
\be
g \leq -\frac{3\hbar(\omega_a-\omega_b)\sqrt{\omega_b\omega_a}}{64 L I_{*}^2}n_p\, .
\ee
In an ideal setup our beam splitter Hamiltonian conserves photon number and adds no noise, unlike an amplifier. It maps the coherent state of the stack mode at $\w_a$ onto a coherent state at $\omega_b$ with the same average occupation number (times efficiency).

To get an estimate of the relevant parameters, we consider, as in~\cite{Pechal2017}, a $5\,\mathrm{nm}$ thick, $50\,\mathrm{nm}$ wide and $2\,\mu\mathrm{m}$ long kinetic inductor with $L=1\,\mathrm{nH}$ \cite{Miki_2009}. Assuming the same crossover current density as determined in \cite{Vissers2015} for a $20\,\mathrm{nm}$ thick and $2.5\,\mu\mathrm{m}$ wide wire, our inductor should have $I_{*}=0.05\,\mathrm{mA}$. We can then estimate the frequency-conversion coupling as
\be
  g_0/2\pi \lesssim& -172\,\mathrm{kHz} \frac{\sqrt{\omega_a\omega_b}}{55\,{\rm GHz}}\frac{(\omega_a-\omega_b)}{248\,{\rm GHz}}\, .
\ee
In the above Hamiltonian we have neglected the coupling of our modes to external baths through their own ports. However, each mode leaks to its own port, at rates $\kappa_a$ and $\kappa_b$. The cooperativity $C$ compares the coupling with these leaks,
\be
C = \frac{4g^2}{\kappa_a \kappa_b}\, .
\ee
Setting $C=1$ gives the optimum for frequency conversion. Below this value the coupling is too weak, above it is too strong, and in both cases photons are reflected instead of converted. It is the converter's version of critical coupling, or impedance matching. 
The number of pump photons required for unit cooperativity $C=1$ is
\be
n_p=\frac{\sqrt{\kappa_a \kappa_b}}{2 g_0}
\ee
This is the pump level that makes conversion optimal. We give example values of $n_p$ relevant to our setup in the next Section after having established the values of $\kappa_{a,b}$ needed to suppress thermal noise below QCD axion sensitivity levels.

%%%%%%%%%%%%%%%%%%%%
\subsection{Thermal Noise}\label{app:Tnoise}
Two modes, $a$ (millimetre wave, frequency $\omega_a$, i.e. the signal frequency coming from the emitter) and $b$ (frequency $\omega_b$, read out by a photon counter centred at $\omega_s$), are coupled by a Kerr nonlinearity driven by a classical pump at $\omega_p$, as discussed in the previous Section. Every process uses two pump photons. Energy conservation fixes two frequencies:
\begin{equation*}
\omega_{\rm in}=\omega_s+2\omega_p, \qquad \omega_{\rm im}=2\omega_p-\omega_s=\omega_{\rm in}-2\omega_s .
\end{equation*}
These are the input frequency converted to $\omega_s$ and the image frequency. With the pump replaced by $\sqrt{n_p}\,e^{-i\omega_p t}$ (pump phase chosen so that $g$ is real),
\begin{equation}
H=\omega_a a^\dagger a+\omega_b b^\dagger b
+g\left(a\,b^\dagger e^{2i\omega_p t}+\text{h.c.}\right)
+g\left(a^\dagger b^\dagger e^{-2i\omega_p t}+\text{h.c.}\right),
\qquad g=g_0 n_p .
\label{eq:H_thermal}
\end{equation}
The first term is conversion: a photon at $\omega_{\rm in}$ becomes a photon at $\omega_s$, and the energy difference goes to the pump. The second term is the image process: two pump photons become a photon at $\omega_s$ plus a photon at $\omega_{\rm im}$. Both terms come from the same quartic term with the same combinatorial factor, so they have the same $g$. Ref.~\cite{Pechal2017} keeps the first term and drops the second by the rotating-wave approximation, as we did in the previous Section. However, the second process is relevan when computing thermal noise at high signal frequencies.

Each mode $x\in\{a,b\}$ decays at rate $\kappa_x=\kappa_x^{e}+\kappa_x^{i}$, into an external line (input field $x_{\rm in}$) and into an internal bath (input field $f_x$). The rates of $a$ evaluated at $\omega_{\rm im}$ are written $\bar\kappa_a^{e},\bar\kappa_a^{i}$. They differ from $\kappa_a^{e},\kappa_a^{i}$ only if the coupling is frequency selective, for example a filter on the input line.

The input--output equations are
\begin{equation}
\dot x=-i[x,H]-\tfrac{\kappa_x}{2}x+\sqrt{\kappa_x^{e}}\,x_{\rm in}+\sqrt{\kappa_x^{i}}\,f_x,
\qquad
x_{\rm out}=\sqrt{\kappa_x^{e}}\,x-x_{\rm in}.
\label{eq:io}
\end{equation}
We move to frames rotating at the carriers, $b\to b\,e^{-i\omega_s t}$ and $a\to a\,e^{-i\omega_{\rm in}t}$ (and likewise for the inputs), and keep the same symbols for the envelopes. With $\Delta_b=\omega_b-\omega_s$ and $\Delta_a=\omega_a-\omega_{\rm in}$, the equations of motion read
\begin{align}
\dot b&=-\left(\tfrac{\kappa_b}{2}+i\Delta_b\right)b-ig\,a-ig\,a^\dagger e^{2i\omega_s t}+\sqrt{\kappa_b^{e}}\,b_{\rm in}+\sqrt{\kappa_b^{i}}\,f_b,\label{eq:b}\\
\dot a&=-\left(\tfrac{\kappa_a}{2}+i\Delta_a\right)a-ig\,b-ig\,b^\dagger e^{2i\omega_s t}+\sqrt{\kappa_a^{e}}\,a_{\rm in}+\sqrt{\kappa_a^{i}}\,f_a.\label{eq:a}
\end{align}
In this frame the conversion term is static, while the image term rotates at $2\omega_s$. We use $O(\omega)=\int dt\,e^{i\omega t}O(t)$. Here $\omega$ is the frequency in the rotating frame: $b(\omega)$ is the lab field at $\omega_s+\omega$, and $a(\omega)$ is the lab field at $\omega_{\rm in}+\omega$. We can solve the equations of motion to obtain
 \be
b_{\rm out}(\omega)=t\,b_{\rm in}(\omega)+l_b\,f_b(\omega)+c\,a_{\rm in}(\omega)+l_a\,f_a(\omega)+d\,a_{\rm in}^\dagger(-\omega-2\omega_s)+\bar l_a\,f_a^\dagger(-\omega-2\omega_s)\, .
\label{eq:out}
 \ee
The response functions are
\begin{align}
t&=\frac{\kappa_b^{e}}{D}-1, &
c&=\frac{-ig\,\chi_a\sqrt{\kappa_b^{e}\kappa_a^{e}}}{D}, &
d&=\frac{-ig\,\chi_{\bar a}\sqrt{\kappa_b^{e}\bar\kappa_a^{e}}}{D},\\
l_b&=\frac{\sqrt{\kappa_b^{e}\kappa_b^{i}}}{D}, &
l_a&=\frac{-ig\,\chi_a\sqrt{\kappa_b^{e}\kappa_a^{i}}}{D}, &
\bar l_a&=\frac{-ig\,\chi_{\bar a}\sqrt{\kappa_b^{e}\bar\kappa_a^{i}}}{D}.
\end{align}
where
\be
\chi_b(\omega)&=&\frac{1}{\kappa_b/2-i(\omega-\Delta_b)} \, , \\
\chi_a(\omega)&=&\frac{1}{\kappa_a/2-i(\omega-\Delta_a)}\, , \\
\chi_{\bar a}(\omega)&=&\chi_a(-\omega-2\omega_s)^*=\frac{1}{\bar\kappa_a/2-i(\omega+\Delta_a+2\omega_s)}\,, \\
D(\omega)&=&\chi_b^{-1}(\w)+g^2\chi_a(\w)-g^2\chi_{\bar a}(\w).
\ee

Each term corresponds to a different physical process:
 \begin{enumerate}
 \item $t\,b_{\rm in}(\omega)$ photons leaking from the counter that are reflected back
 \item $l_b\,f_b(\omega)$ internal losses of the converter (i.e. thermal noise in the converter)
 \item $c\,a_{\rm in}(\omega)$ converter signal, with $c$ the conversion efficiency (i.e. thermal noise in the emitter and chain leading from emitter to converter)
 \item $l_a\,f_a(\omega)$ loss channel of the high-frequency photons from the emitter, converted to the signal frequency.
 \item $d\,a_{\rm in}^\dagger(-\omega-2\omega_s)$ image photons at $\w_{\rm im}$ created by the term that we had dropped under the rotating-wave approximation. The image photon goes back into the external millimiter line.
 \item $\bar l_a\,f_a^\dagger(-\omega-2\omega_s)$ same as 5. with the image photon lost to $a$'s internal losses.
 \end{enumerate}
We consider all inputs to be independent thermal fields, with 
 \be
 \langle x^\dagger(\omega)x(\omega')\rangle&=&2\pi\bar n(\w)\,\delta(\omega-\omega')\nn  \\
 \langle x(\omega)x^\dagger(\omega')\rangle&=&2\pi(\bar n(\w)+1)\,\delta(\omega-\omega')\, ,
 \ee
 where $\bar n$ is the Bose occupation number. The counter measures the normally ordered flux, 
 \be
 \langle b_{\rm out}^\dagger(\omega)b_{\rm out}(\omega')\rangle=2\pi\,n_s(\omega)\,\delta(\omega-\omega')\, .
 \ee
 Assuming that everything is at the same temperature we obtain
\begin{equation}
n_s(\omega)=\left(|t|^2+|l_b|^2\right)\bar n(\omega_s+\omega)+\left(|c|^2+|l_a|^2\right)\bar n(\omega_{\rm in}+\omega)+\left(|d|^2+|\bar l_a|^2\right)\left[\bar n(\omega_{\rm im}-\omega)+1\right].
\label{eq:ns}
\end{equation}
From here we can estimate the dark count rate coming from thermal photons. For a counter with peak efficiency $\epsilon_{\rm qubit}$ and a Lorentzian response of full width $\kappa_s$ centered at $\omega_s$,
\begin{equation}
\Gamma=\epsilon_{\rm qubit}\int\frac{d\omega}{2\pi}\,\frac{(\kappa_s/2)^2}{\omega^2+(\kappa_s/2)^2}\,n_s(\omega) \simeq \epsilon_{\rm qubit} \frac{\kappa_s}{4} n_s(0)\, ,  
\label{eq:Gamma}
\end{equation}
where in the last equality we have used the fact that our counters are the narrowest component of this readout chain $\kappa_s/2\pi \simeq 230$~kHz~\cite{May2025cSMPD}. 

Therefore we can focus on
\be
n_s(0)=\left(|t|^2+|l_b|^2\right)\bar n(\omega_s)+\left(|c|^2+|l_a|^2\right)\bar n(\omega_{\rm in})+\left(|d|^2+|\bar l_a|^2\right)\left[\bar n(\omega_{\rm im})+1\right].
\ee
If we take $\w_a < \w_s$ (for instance our initial frequency of the scan $\w_a=8$~GHz) the image term does not exist (it does not respect energy conservation) and the other two terms obey the hierarchy $n(\omega_s)\ll n(\omega_{\rm in})$, since $\omega_{\rm in} < \omega_s$. Additionally, if we fix the cooperativity $C=\frac{4g^2}{\kappa_a \kappa_b}=1$, to maximize frequency conversion $|c|^2 \simeq 1$, unitarity implies $l_a\simeq 0$ and finally $n_s(0)\simeq \bar n(\omega_{\rm in})$. This sets our maximum allowed temperature
\be
\Gamma \lesssim 1/s \rightarrow T\simeq 33\,{\rm mK}\, ,
\ee
independently of $\kappa_{a,b}$. At higher frequencies the situation is different. When the image process is present we have a noise floor that exists even at $T=0$, given by
\be
n_s^{\rm min}(0)=\left(|d|^2+|\bar l_a|^2\right)\simeq \frac{\kappa_b^{e}}{\kappa_b}\,\frac{\kappa_a\bar\kappa_a}{16\,\omega_s^2} \, ,
\ee
which forces $\kappa_a \lesssim 2\pi \times 130$~MHz, if we still want $\Gamma < 1/s$. Once this condition is satisfied, the term $\bar n(\w_s)$ dominates since it is exponentially larger than the other occupation numbers. This happens even if $|t|^2+|l_b|^2 \ll |c|^2$. If we solve numerically Eq.~\eqref{eq:Gamma} we get that this term starts dominating around $35$~GHz, above which the maximal temperature becomes independent of signal frequency and is approximately
\be
\w_a \gtrsim 2\pi\times35\, {\rm GHz} \quad T \lesssim 100\,{\rm mK}\, .
\ee

%%%%%%%%%%%%%%%%%%%%%%%
\subsection{Scan Range}
In previous Section we have seen that the image process, even if subleading under the rotating wave approximation, is relevant to thermal noise in our frequency converter. Unfortunately this term comes back to bite us also when we try to scan the signal frequency. The full Hamiltonian, including this term, reads
\begin{equation}
H=\omega_a a^\dagger a+\omega_b b^\dagger b
+g\left(a\,b^\dagger e^{2i\omega_p t}+\text{h.c.}\right)
+g\left(a^\dagger b^\dagger e^{-2i\omega_p t}+\text{h.c.}\right),
\qquad g=g_0 n_p .
\end{equation}
The second interaction term creates a photon at the signal frequency $\w_b$ and one at $2\w_p-\w_b$. The signal photon is completely spurious and has nothing to do with the axion, so we want to make sure that the rate from this process doesn't exceed the dark count rate of our final detector. As shown in the previous Section the condition to impose is
\be
\Gamma = \int \frac{d\w}{2\pi}\frac{(\kappa_s/2)^2}{\w^2+(\kappa_s/2)^2}(|d(\w)|^2+|\bar l_a(\w)|^2)(\bar n(\w_{\rm im}-\w)+1) < 1/s \, 
\ee
where $\kappa_s$ is the width of the counter and 1.2/s its nominal dark count rate.
An effective way to see why this limits the scan range is the following. Take $\bar l_a(\w)\simeq 0$ (no internal losses). Imagine that $|c|^2 \simeq 1$ by changing the pump (where $c$ is the frequency conversion efficiency defined in the previous Section). Then
\be
|d|^2 \simeq \frac{|d|^2}{|c|^2} = \frac{\delta^2 + (\kappa_a/2)^2}{(2 \w_s)^2} \, ,
\ee
where
\be
\delta \equiv m_a-\w_a \, .
\ee
Then as we increase $\delta$, also $\Gamma$ increases and at some point it exceeds our upper bound. If we have already chosen all other parameters to satisfy the upper bound on resonance ($\delta=0$) then we start having a problem only when
\be
\delta \simeq \kappa_a/2 \lesssim 2\pi\times 65\,{\rm MHz}\, ,
\ee
where the upper bound on $\kappa_a$ is derived in the previous Section precisely from the requirement of keeping noise from the image process below the intrinsic dark count rate of the receiver.

The only way around this is to tune the resonant frequency $\w_a$ of the converter. There are several ways to do it: 1) We can add a bias DC current to change the kinetic inductance~\cite{Vissers2015, Mahashabde2020, Vissers2026} 2) realize $a$ as a cavity mode~\cite{Suleymanzade2020, Tian2026, Braggio:2024xed, Anferov:2019xrz}, then mechanically tune the cavity 3) Realize $a$ as the mode of a lumped circuit coupled to the non-linear element (with $b$ and $c$ other resonant modes of the circuit) as proposed in~\cite{Pechal2017}, but add a tunable inductance (a SQUID) to change $\w_a$~\cite{PalaciosLaloy2008, CastellanosBeltran2008}. None of these options have been tested in all our frequency range and the architecture proposed in~\cite{Pechal2017} has $\kappa_a \simeq 2$~GHz and the internal quality factor of mode $a$ about a factor of 10 too small, so we are not arguing for the exact same architecture. In practice further experimental tests are warranted, but based on results in the microwave regime one can expect a scanning range between $3\%$ to $30\%$ of the central frequency so something between 140 and 14 converters to scan our whole 15 to 500 GHz range.

\subsection{Pump Width}
We model the effects of a finite width for the pump as a slowly-varying time-dependent phase
\be
c\to c+\sqrt{n_p}\;e^{-i[\omega_p t+\varphi(t)]}\, .
\ee
Typical sources at the frequencies of interest here are much narrower than $100$~MHz, so we can neglect $\dot \varphi$ compared to $\kappa_{a,b}$. In this limit the equations of motion and input-output relations given in Section~\ref{app:Tnoise} are unchanged, provided that we replace $b$ with $\tilde b=e^{-2i\varphi(t)}\,b$. Therefore the effect of the pump width is simply to smear the signal in frequency space, since the new $b_{\rm out}$ will be a convolution in frequency space of the ideal one with the PSD of the pump phase noise. We can define the PSD of the signal for an infinitely narrow pump as
\be
\langle b^\dagger_{\rm out}(\w)b_{\rm out}(\w')\rangle=2\pi S_{\rm out}(\w)\delta(\w-\w')\, .
\ee
For a pump of finite width we get
\be
\tilde S_{\rm out}(\w) = \int \frac{d\w'}{2\pi}S_{\rm out}(\w')S_{\varphi\varphi}(\w-\w')\, ,
\ee
where
\be
S_{\varphi\varphi}(\w)=\int d\tau e^{-i\w \tau}\langle e^{2i [\varphi(t+\tau)-\varphi(t)}\rangle\, .
\ee
To get some analytic intuition we can model $S_{\varphi\varphi}$ as a Lorentzian of width $4\kappa_c$ and for simplicity we do the same also for the axion. In this simplified toy model the final rate of signal photons, as seen by the counter is rescaled by
\be
\tilde \Gamma_{\rm sig} \simeq \Gamma_{\rm sig}\frac{\kappa_s}{\kappa_s+\kappa_{\rm axion}+4\kappa_c}\, .
\ee
This is not a full calculation, but it shows that the pump width can be neglected whenever it is smaller than $\max[\kappa_s,\kappa_{\rm axion}] \gtrsim 2\pi\times 230$~kHz. In the main text we take the pump to be narrower than this upper bound and neglect its width.

\section{Magnon and axion quality factors}
\label{app:qualityfactorsupplemental}

\subsection{Magnon linewidth and quality factor}

We take the bias field along the aniostropy easy axis of $\mathrm{MnF}_2$ and
use the uniform mode dispersion in the collinear phase below the
spin-flop transition 9.33 T [Fig.~\ref{sketchAM}]
\begin{equation}
  f_\pm(B_0)=f_0\pm\bar\gamma |B_0|,
  \qquad
  \bar\gamma=\frac{|\gamma|}{2\pi}.
  \label{s:mnf2_branch_dispersion}
\end{equation}
Both figures use the benchmark values $f_0=261.3\,\mathrm{GHz}$ and
$\bar\gamma=27.99\,\mathrm{GHz/T}\simeq28.0\,\mathrm{GHz/T}$.

\begin{figure*}[!t]
  \centering
    \includegraphics[width=0.95\textwidth]{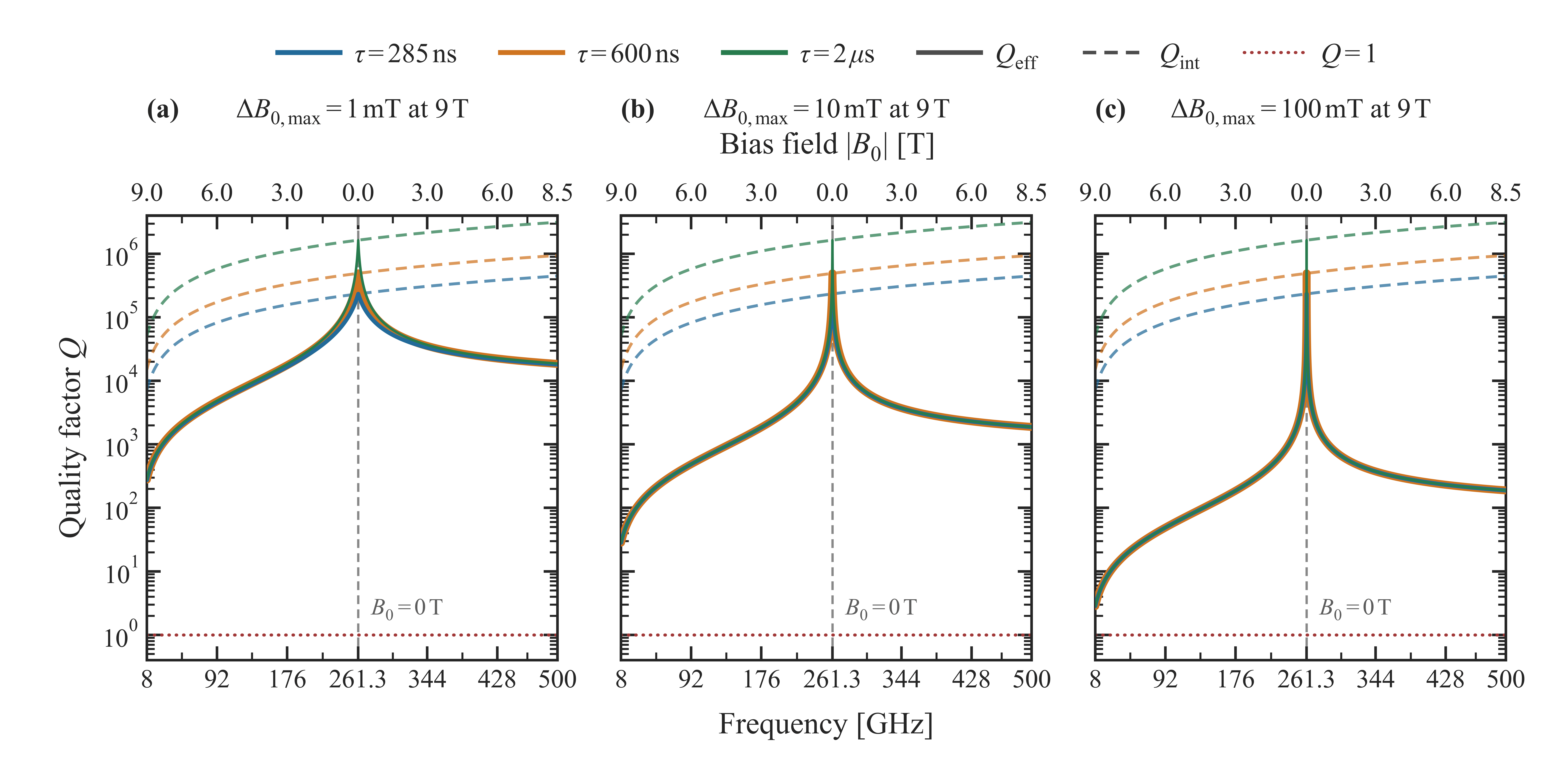}
  \caption{Effective (solid) and intrinsic (dashed) magnon quality
    factors for the assumed amplitude decay times $\tau=2\,\mathrm{ns}$,
    $600\,\mathrm{ns}$, and $2\,\mu\mathrm{s}$. Panels (a)--(c)
    use modeled field spreads $\Delta B_{0,\max}=1$, $10$, and
    $100\,\mathrm{mT}$ at $B_{\mathrm{ref}}=9\,\mathrm{T}$,
    respectively. The upper axes show the bias field magnitude
    $|B_0|$. The vertical dashed lines mark the zero-field resonance
    $f_0=261.3\,\mathrm{GHz}$.}
  \label{fig:mnf2-quality-factor}
\end{figure*}
For a transverse magnon amplitude that decays as $e^{-t/\tau}$, the
normalized intrinsic power line is
\begin{align}
  \mathcal L_{\mathrm{int}}(f)
  &=\left|\frac{1}{\tau}\int_0^\infty \mathrm dt\,
     e^{-t/\tau} e^{2\pi i(f-f_\pm)t}\right|^2=\frac{1}{1+[2\pi\tau(f-f_\pm)]^2}.
  \label{s:mnf2_intrinsic_lorentzian}
\end{align}
It falls to half its peak at $|f-f_\pm|=1/(2\pi\tau)$, so the intrinsic
full width at half maximum (FWHM) is
$\Delta f_{\mathrm{int}}=1/(\pi\tau)$ and
$Q_{\mathrm{int}}=\pi f_\pm\tau$. We parameterize the spatial spread of the longitudinal bias field over the active material by its modeled FWHM,
\begin{equation}\label{s:mnf2_field_inhomogeneity}
   \begin{aligned}
  \Delta B_0(B_0)&=\epsilon_B |B_0|,
  &\epsilon_B&=\frac{\Delta B_{0,\max}}{B_{\mathrm{ref}}},\\
  \Delta f_{\mathrm{inhom}}(B_0)&=\bar\gamma\,\Delta B_0(B_0),
  &B_{\mathrm{ref}}&=9\,\mathrm{T}.
\end{aligned} 
\end{equation}

A Lorentzian distribution of local resonance frequencies convolved with
Eq.~\eqref{s:mnf2_intrinsic_lorentzian} has the sum of the two FWHMs.
We use this additive-width approximation for the spatially averaged
magnon line,
\begin{equation}  \label{s:qeffective}
    \begin{aligned}
  \Delta f_{\mathrm m}(B_0,\tau)
  &=\Delta f_{\mathrm{int}}(\tau)
    +\Delta f_{\mathrm{inhom}}(B_0), \\
  Q_{\mathrm{eff}}(B_0,\tau)
  &=\frac{f_\pm(B_0)}{\Delta f_{\mathrm m}(B_0,\tau)}.
\end{aligned}
\end{equation}

For other field profiles, the measured distribution of local frequencies
sets the convolution and its linewidth. In the effective Lorentzian used
for the sensitivity projections in Fig.~\ref{fig:sensitivity}, the
angular-frequency half width in the resonance denominator of $\mu_-$ is
$\Delta_\omega=\pi\Delta f_{\mathrm m}$. On resonance, Eq.~\eqref{s:mnf2_branch_dispersion} gives $\bar\gamma|B_0|=|f-f_0|$. It follows that
\begin{equation}
  \Delta f_{\mathrm m}(f,\tau)
  =\frac{1}{\pi\tau}+\epsilon_B |f-f_0|.
  \label{s:mnf2_linewidth_frequency}
\end{equation}
As $|B_0|$ decreases, the lower branch shifts up and the upper branch
shifts down while the inhomogeneous linewidth decreases on both
branches. At $B_0=0$ the modeled field contribution vanishes and
$Q_{\mathrm{eff}}=Q_{\mathrm{int}}=\pi f_0\tau$. For
$\tau=285\,\mathrm{ns}$, $600\,\mathrm{ns}$, and $2\,\mu\mathrm{s}$,
this gives $2.3\times10^5$, $4.93\times10^5$, and $1.64\times10^6$,
respectively. Away from the resonance, the two long-lifetime curves
approach each other once $\epsilon_B|f-f_0|$ exceeds both intrinsic
linewidths. Their zero-field values differ by the lifetime ratio
$2\,\mu\mathrm{s}/(600\,\mathrm{ns})\simeq3.33$. For a target quality factor $Q_*$, the condition $Q_{\mathrm{eff}}>Q_*$ reduces to
$f>Q_*[\Delta f_{\mathrm{int}}+\epsilon_B|f-f_0|]$.
On the lower branch its threshold is
\begin{equation}
  f_{\mathrm{lower}}(Q_*)=
  \frac{Q_*(\Delta f_{\mathrm{int}}+\epsilon_B f_0)}
       {1+Q_*\epsilon_B}.
  \label{s:mnf2_quality_threshold}
\end{equation}
For $\tau=2\,\mu\mathrm{s}$ and the largest plotted spread,
$\Delta B_{0,\max}=100\,\mathrm{mT}$,
Eq.~\eqref{s:mnf2_quality_threshold} gives
$f_{\mathrm{lower}}(100)=137.53\,\mathrm{GHz}$.
The upper branch stays above $Q_{\mathrm{eff}}=100$ up to the
$500\,\mathrm{GHz}$ endpoint, where $Q_{\mathrm{eff}}\simeq189$.

Spatial variation of strain or defect density can produce a distribution
of local anisotropies and resonance frequencies~\cite{McMichael2003}.
The easy-axis resonance depends on both exchange and anisotropy
fields \ref{eq:magnondisprel}, and its temperature
dependence has been measured in $\mathrm{MnF}_2$~\cite{JohnsonNethercot1959MnF2}.
Temperature gradients can therefore also contribute to a residual spread
of $f_0$. Figure~\ref{fig:mnf2-quality-factor} sets this residual
broadening to zero, hence the calculated zero-field values are intrinsic
limits for the assumed lifetimes.

\subsection{Axion linewidth and magnetic-field tuning}

In natural units, the axion angular frequency is
$\omega_a\simeq m_a(1+v^2/2)$ for axion speed $v\ll1$.
The virial velocity distribution gives a fractional frequency width of
order $10^{-6}$~\cite[Eq.~(5) and the discussion that follows]{AdairEtAl2022CASTCAPP}.
We characterize the halo signal at target axion frequency $\nu_a=\omega_a/2\pi$ by
\begin{equation}
  \Delta \nu_a=\frac{\nu_a}{Q_a},\qquad Q_a=10^6 .
  \label{s:mnf2_axion_linewidth}
\end{equation}
The central bias field is set by $f_\pm(B_0)=\nu_a$, with the lower branch
for $\nu_a<f_0$ and the upper branch for $\nu_a>f_0$. Converting the axion
linewidth to an equivalent bias-field interval using the magnitude
$\bar\gamma$ of the branch slope gives
\begin{equation}\label{s:mnf2_axion_field_width}
\begin{aligned}
  |B_0(\nu_a)|&=\frac{|\nu_a-f_0|}{\bar\gamma},\quad\Delta B_a(\nu_a)=\frac{\Delta \nu_a}{\bar\gamma}
                =\frac{\nu_a}{Q_a\bar\gamma},\\
  \frac{\Delta B_a(\nu_a)}{|B_0(\nu_a)|}
       &=\frac{1}{Q_a}\frac{\nu_a}{|\nu_a-f_0|},
       \qquad \nu_a\ne f_0.
\end{aligned}
\end{equation}

At $\nu_a=f_0$ both magnon branches meet at zero bias. The relative
interval is undefined there, while the absolute interval is
$\Delta B_a(f_0)=9.34\,\mu\mathrm{T}$.

\begin{figure}[!b]
  \centering
  \includegraphics[width=\columnwidth,height=4.65in,keepaspectratio]{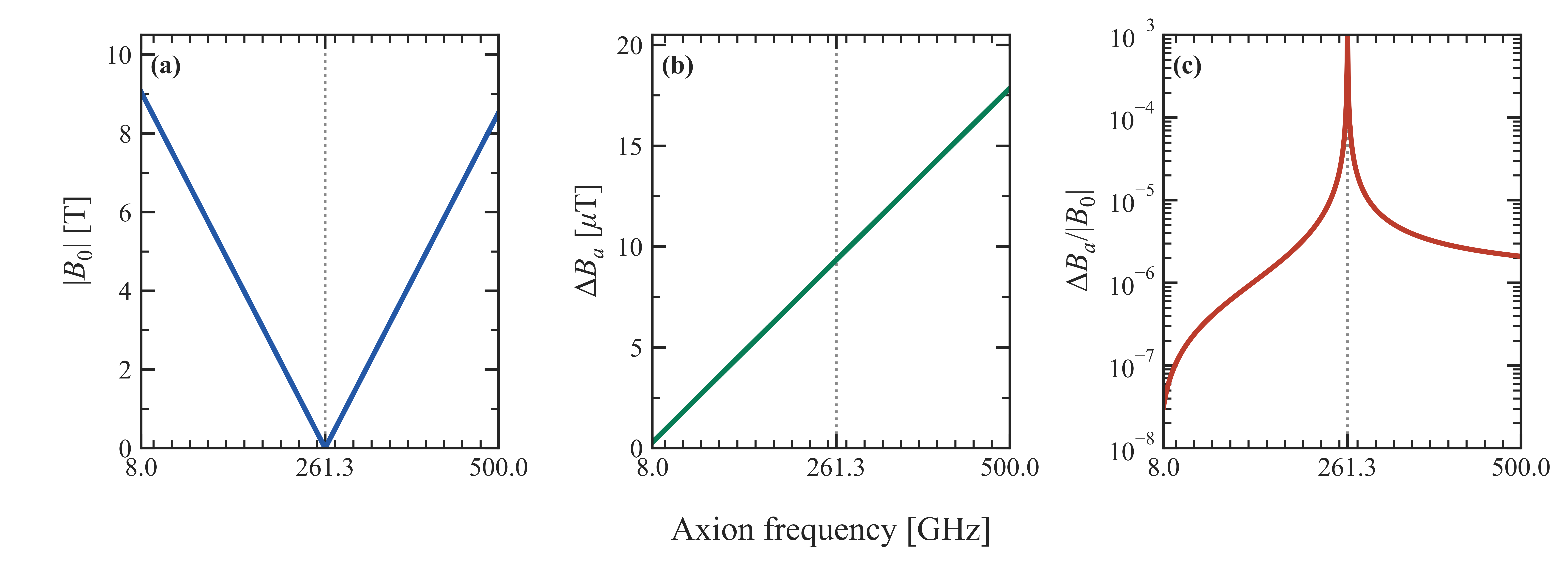}
  \caption{(a) Bias field magnitude $|B_0|$ required to tune the
    lower or upper magnon branch to target axion frequency $\nu_a=\omega_a/2\pi$.
    (b) Equivalent field interval $\Delta B_a$ for $Q_a=10^6$.
    (c) Fractional interval $\Delta B_a/|B_0|$, shown on a logarithmic
    scale. The vertical dotted lines mark $f_0=261.3\,\mathrm{GHz}$.
    The fractional interval is undefined at $f_0$.}
  \label{fig:mnf2-axion-field-tuning}
\end{figure}

\begin{table}[!htb]
  \caption{Bias field and axion equivalent field width at the marked
    frequencies of Fig.~\ref{fig:mnf2-axion-field-tuning}.
    The dash denotes the undefined ratio at zero bias.}
  \label{tab:mnf2-axion-field-tuning}
  \centering
  \begin{tabular}{rccc}
    \hline
    $\nu_a$ (GHz) & $|B_0|$ (T) & $\Delta B_a$ ($\mu$T)
      & $\Delta B_a/|B_0|$ \\
    \hline
    $8$     & $9.05$ & $0.29$  & $3.2\times10^{-8}$ \\
    $100$   & $5.76$ & $3.57$  & $6.2\times10^{-7}$ \\
    $261.3$ & $0$    & $9.34$  & \textemdash \\
    $500$   & $8.53$ & $17.86$ & $2.1\times10^{-6}$ \\
    \hline
  \end{tabular}
\end{table}

A central field of $9.00\,\mathrm{T}$ tunes the lower branch to
$9.39\,\mathrm{GHz}$ in Eq.~\eqref{s:mnf2_branch_dispersion}.
Reaching the $8\,\mathrm{GHz}$ benchmark requires $9.05\,\mathrm{T}$. The field interval relevant to a scan is set by the spectral overlap. For a readout with nearly constant transmission across the overlap, the field dependence of the signal is proportional to
\begin{equation}
  \int \mathrm df\, S_a(f;\nu_a)\,
               \mathcal L_{\mathrm m}\!\left(f-f_\pm(B_0)\right),
  \label{s:mnf2_axion_magnon_overlap}
\end{equation}
where $S_a$ is the axion spectrum and $\mathcal L_{\mathrm m}$ is the
magnon power response of width $\Delta f_{\mathrm m}$. When
$Q_{\mathrm{eff}}\gg Q_a$ at resonance, the axion spectrum sets
the characteristic field scale $\Delta B_a$. When
$Q_{\mathrm{eff}}\ll Q_a$, the scale of the overlap for broadband
readout is $\Delta f_{\mathrm m}/\bar\gamma$.
For comparable widths, Eq.~\eqref{s:mnf2_axion_magnon_overlap}
determines the dependence on detuning. A change of central field
$\delta B_0$ shifts the resonance by $\bar\gamma|\delta B_0|$ in magnitude.
The tolerable detuning loss over a dwell sets the corresponding budget
for field-setting error and drift.
In Eq.~\eqref{s:mnf2_linewidth_frequency}, the criterion
$Q_{\mathrm{eff}}>Q_a$ on resonance is
$\Delta f_{\mathrm m}(\nu_a,\tau)< \nu_a/Q_a$. Within the plotted band,
only $\tau=2\,\mu\mathrm{s}$ meets this criterion. The lower edge
is $f_{\mathrm{lower}}(Q_a)$ from Eq.~\eqref{s:mnf2_quality_threshold}.
On the upper branch, solving the same inequality with
$|\nu_a-f_0|=\nu_a-f_0$ gives, for $Q_a\epsilon_B>1$,
\begin{equation}
  f_{\mathrm{upper}}(Q_a)
  =\frac{Q_a(\epsilon_B f_0-\Delta f_{\mathrm{int}})}
        {Q_a\epsilon_B-1}.
  \label{s:mnf2_axion_quality_upper_crossing}
\end{equation}
The resulting intervals have widths of approximately $1.84\,\mathrm{GHz}$,
$184\,\mathrm{MHz}$, and $18.4\,\mathrm{MHz}$ for
$\Delta B_{0,\max}=1$, $10$, and $100\,\mathrm{mT}$, respectively.
For example, at zero bias the axion width is $261.3\,\mathrm{kHz}$
and the intrinsic magnon width for $\tau=2\,\mu\mathrm{s}$ is
$159.2\,\mathrm{kHz}$. In the additive-width approximation Eq.~\ref{s:qeffective}, retaining
$Q_{\mathrm{eff}}>Q_a$ requires that any residual contribution 
be below approximately $102\,\mathrm{kHz}$.

Field setting resolution and temporal stability concern the central
bias field. Maly \textit{et al.} demonstrated a field-setting resolution of $10\,\mu\mathrm{T}$ near $5\,\mathrm{T}$ with an NMR field lock
and estimated a short-term jitter of $0.4$~ppm
($\simeq2\,\mu\mathrm{T}$ at $5\,\mathrm{T}$) from consecutive EPR
shots~\cite[Fig.~4 and accompanying text]{MalyEtAl2006FieldLock}.
Spatial homogeneity concerns the field distribution across the
sample in Eq.~\eqref{s:mnf2_field_inhomogeneity}. For example,
Cryomagnetics specifies $\pm0.1\%$ homogeneity over a
$10\,\mathrm{mm}$ diameter spherical volume for a reference $9\,\mathrm{T}$
C-Mag design, corresponding to $\pm9\,\mathrm{mT}$ about the
central field~\cite{CryomagneticsCMag9T}.
Its high-homogeneity category specifies better than $\pm100$~ppm
over the same diameter, equivalent to $\pm0.9\,\mathrm{mT}$ when
applied at $9\,\mathrm{T}$~\cite{CryomagneticsHighHomogeneity}.
These tolerances are quoted about the central field over a specified
volume. The linewidth model uses the FWHM of the field distribution
over the active sample. A modeled $1\,\mathrm{mT}$ FWHM contributes
$27.99\,\mathrm{MHz}$ of magnon broadening at $9\,\mathrm{T}$, so the
field map over the full active volume determines the applicability
of the assumed spread.

\section{Spatial Form Factor \texorpdfstring{$\boldsymbol{\mathcal{F}_{q}(k_a)}$}{Fq(ka)}}
\label{FormFactor}  
\begin{figure}[!htb]
  \centering
  \includegraphics[width=0.5\linewidth]{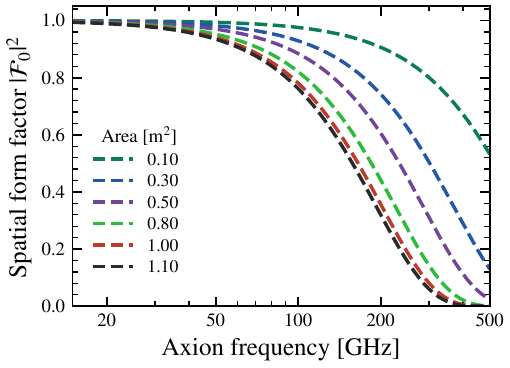}
  \caption{Squared spatial form factor from Eq.~\eqref{eq:form_factor_rms}
    for the uniform magnon mode of square slabs with
    $A\in\{0.10,0.30,0.5,0.80,1.00,1.10\}\,\mathrm{m}^2$.
    The curves span $15$--$500\,\mathrm{GHz}$ and use the RMS in-plane
    wave-vector components at $v_a=10^{-3}$.}
  \label{fig:form_factor}
\end{figure}

The axion--magnon conversion rate into a mode of wave vector $\bm q$
contains the squared spatial overlap $|\mathcal F_{\bm q}(\bm k_a)|^2$
of the axion plane wave with that mode [see Eq.~\ref{eq:Psig}].
Let $\Delta\bm k=\bm k_a-\bm q$ and let $N$ be the number of lattice
positions $\bm r$ in the sum [Eq.~\ref{eq:form_factor_slab}]. We center a rectangular slab of lateral
dimensions $L_x$ and $L_y$ at the origin. When the phase variation across
its thickness $d$ is small, $|\Delta k_z|d\ll1$, the normalized lattice
sum reduces in the continuum limit to an integral over the slab
plane~\cite{ChigusaEtAl2024FiniteSize},
\begin{align}
  \mathcal F_{\bm q}(\bm k_a) = \frac{1}{N}\sum_{\bm r} e^{i\Delta\bm k\cdot\bm r}\simeq \prod_{j=x,y}\frac{1}{L_j}
     \int_{-L_j/2}^{L_j/2}\!\mathrm{d}r_j\,e^{i\Delta k_jr_j}= \prod_{j=x,y}\operatorname{sinc}\!\left(\frac{\Delta k_j L_j}{2}\right),
  \label{eq:form_factor_slab}
\end{align}
%For a nonrelativistic axion of speed $v_a \simeq 10^{-3}$, the wave number is $k_a\simeq m_a v_a$
%and the angular frequency is $\omega_a\simeq m_a$.
%The ordinary frequency plotted in Fig.~\ref{fig:form_factor} is
%$\nu_a=\omega_a/(2\pi)$. 
We consider the uniform magnon mode $\bm q\approx\bm 0$ of a
square slab with $L_x=L_y=L=\sqrt A$ and evaluate the form factor. To estimate $\F$ we neglect the sun's velocity and take $\langle k_{a,j}^2\rangle=k_a^2/3\simeq 10^{-6} m_a^2/3$ for each direction. Substituting the root-mean-square (RMS) value $k_a/\sqrt{3}$ into both
factors of Eq.~\eqref{eq:form_factor_slab} gives
\begin{equation}
  \left.|\mathcal F_{\bm 0}|^2\right|_{\mathrm{RMS}}
  =\operatorname{sinc}^{4}x,
  \qquad
  x=\frac{k_a L}{2\sqrt{3}}
    \simeq 10^{-3}\frac{m_a \sqrt A}{2\sqrt{3}}.
  \label{eq:form_factor_rms}
\end{equation}
Expanding Eq.~\eqref{eq:form_factor_slab} before averaging over directions
gives $\langle|\mathcal F_{\bm 0}|^2\rangle
=1-2x^2/3+\mathcal O(x^4)$, in agreement with the RMS estimate through
order $x^2$. The directional average smooths the zeros of the RMS curves
because the in-plane phase differences vary with the incident direction. In Fig.~\ref{fig:form_factor} we show Eq.~\eqref{eq:form_factor_rms} as a function of the axion frequency $\nu_a=m_a/2\pi+O(v_a^2)$.

At high frequencies the de Broglie wavelength of the axion starts becoming comparable to the size of the apparatus. Then, as expected, the spatial overlap between the rapidly oscillating axion field and the uniform $(\mathbf{q}\simeq 0)$ magnon mode starts decreasing. 

\section{Nonlinear Griffith plate fracture}\label{app:breaking}

We consider a horizontal square $\mathrm{MnF_2}$ plate of thickness $d$
and clear unsupported area $L_x^2$, simply supported along all four edges.
The elastic response is described by Melcher's single-crystal stiffnesses
at $4.2\,\mathrm{K}$~\cite[Table II]{Melcher1970MnF2},
\begin{equation}
\begin{gathered}
\{c_{11},c_{33},c_{44},c_{66},c_{12},c_{13}\}=\{109.2,173.9,32.02,77.36,86.4,74.6\}\,\mathrm{GPa}.
\end{gathered}
\end{equation}
Imposing $\sigma_{zz}=0$ in the plate frame gives the reduced
plane-stress stiffness $Q_{ij}=c_{ij}-c_{i3}c_{3j}/c_{33}$ for
$i,j\in\{1,2,6\}$. Let $\boldsymbol u$ and $w$ denote the in-plane and transverse
displacements. The orthotropic F\"oppl--von K\'arm\'an model retains
the in-plane stretching induced by transverse deflection
\cite[Eqs.~(1)--(5)]{Thurston1989ModalInteraction}. The midplane strain
and the stresses on the two plate faces are
\begin{align}
\boldsymbol\varepsilon_0
&=\operatorname{sym}\nabla\boldsymbol u+
  \tfrac12\nabla w\otimes\nabla w,\\
\boldsymbol\sigma^\pm
&=\mathsf Q:\left(\boldsymbol\varepsilon_0
  \mp\tfrac d2\nabla^2 w\right)
\label{eq:mnf2-fracture-face-stress}
\end{align}
where the colon $(:)$ operator denotes double contraction over Cartesian components $i,j,k,l \in \{1,2\}$, defined as $\sigma^\pm_{ij} = (\mathsf{Q}:\boldsymbol{\varepsilon})_{ij} = \sum_{k=1}^{2}\sum_{l=1}^{2} Q_{ijkl}\,\varepsilon_{kl}$. Integrating through the thickness gives the membrane and bending terms in the potential minimized by the Ritz calculation,
\begin{equation}
\Pi=\int_\Omega\!
\left[
\tfrac d2\boldsymbol\varepsilon_0:\mathsf Q:\boldsymbol\varepsilon_0+
\tfrac{d^3}{24}\boldsymbol\kappa:\mathsf Q:\boldsymbol\kappa-qw
\right]\mathrm dA ,
\end{equation}
where $\Omega$ is the plate domain, $\boldsymbol\kappa=\nabla^2w$, and
$q$ is the uniform downward load per unit area. At each simply supported edge, we impose $w=0$ and $M_{nn}=0$, where $M_{nn}=\boldsymbol n^{\mathsf T}\mathbf M\boldsymbol n$ is the normal component of the bending-moment tensor per unit edge length, and $\boldsymbol n$ is the outward unit normal to the edge in the plane of the plate~\cite[Sec.~28]{Timoshenko1959Plates}. The in-plane edge tractions vanish for sliding
supports, while in-plane restraint imposes $\boldsymbol u=0$ at the
edges. With equal pressure on the two faces, the load is due to
self-weight, $q=\rho gd$, with
$\rho=3.92\times10^3\,\mathrm{kg\,m^{-3}}$
\cite{Melcher1970MnF2}. A shallow surface flaw of depth $a$ is approximated as a straight edge crack with $K_I\simeq Y\max(0,\sigma_n)\sqrt{\pi a}$, where $Y=1.12$ and $\sigma_n$ is the tensile stress normal to the flaw plane \cite{Tada2000Cracks}. In anisotropic plane strain, the mode-I energy release rate is $\mathcal G_I=H_I(\theta)K_I^2$, where $H_I=(\mathsf L^{-1})_{22}/2$ and $\mathsf L$ is the Barnett--Lothe tensor in the local crack frame \cite[Eqs.~(3.24) and (4.1)--(4.5)]{Lin2000FractureParameters}. The angle $\theta$ specifies the in-plane flaw normal. Applying Griffith's balance $\mathcal G_I=2\gamma$ \cite[Sec.~2]{Griffith1921Rupture} gives the fracture index
\begin{equation}
\mathcal R=\max_{x,y,\pm,\theta}
\sqrt{\frac{H_I(\theta)K_I^2}{2\gamma}} ,
\label{eq:mnf2-fracture-griffith}
\end{equation}
with crack-growth onset at $\mathcal R=1$. The maximum is taken over
both plate faces and all in-plane flaw orientations.

\begin{figure}[!htb]
  \centering
  \includegraphics[width=0.6\linewidth]{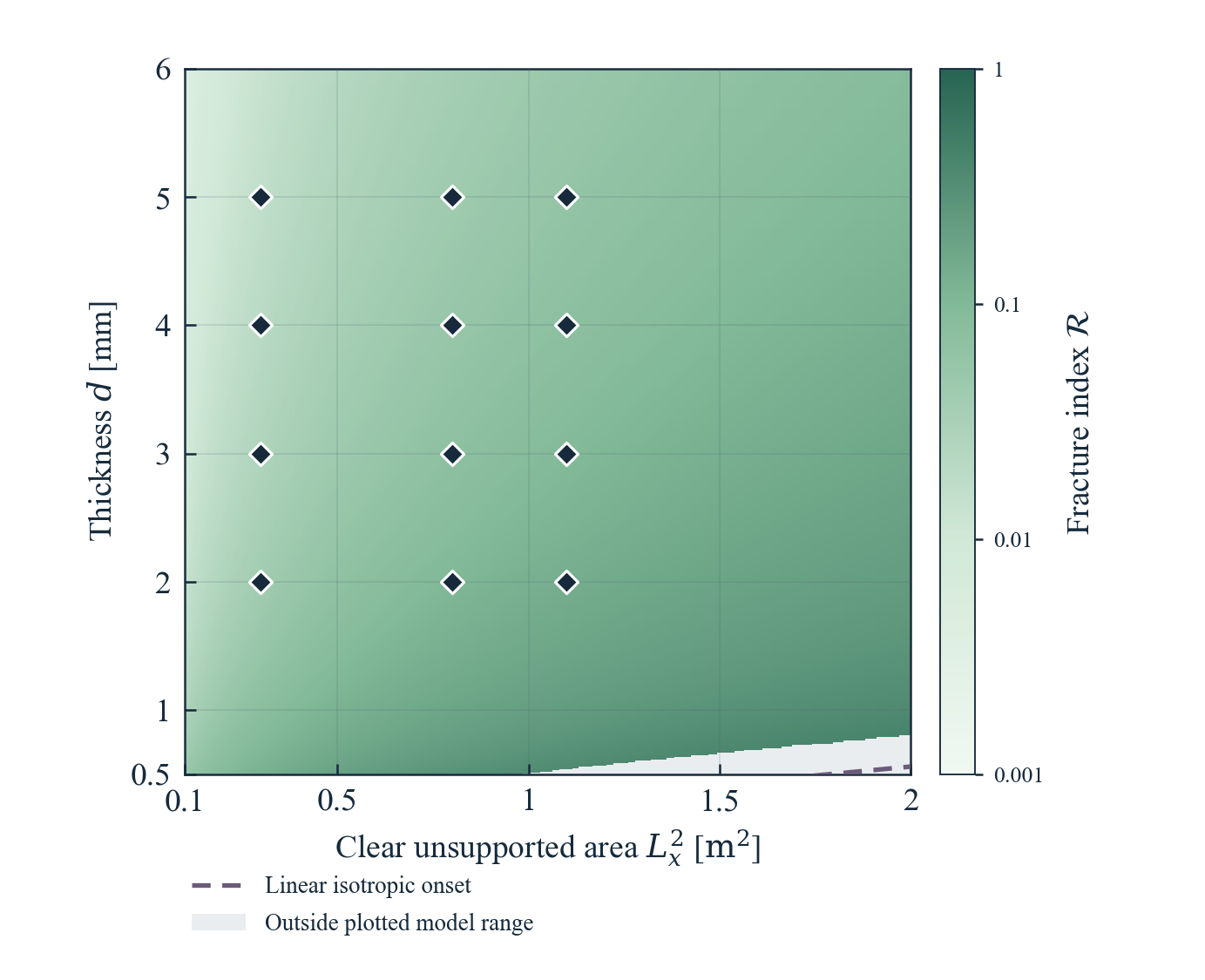}
  \caption{Mode-I fracture index $\mathcal R$ as a function of unsupported
  area $L_x^2$ and thickness $d$ for a simply supported $\mathrm{MnF_2}$
  plate under self weight with in-plane sliding edges. Diamonds mark reference geometries used in the text. The dashed curve gives the
  fracture-onset threshold of the linear isotropic plate
  model~\cite[Sec.~30]{Timoshenko1959Plates}. Gray denotes geometries
  outside the plotted calculation range.}
  \label{fig:mnf2-fracture-4p2k}
\end{figure}

Figure~\ref{fig:mnf2-fracture-4p2k} shows $\mathcal R$ under self-weight
for sliding supports, using flaw $a=25\,\mu\mathrm m$ and
$\gamma=0.85\,\mathrm{J\,m^{-2}}$. The marked geometries
$(L_x^2,d)=(0.3\,\mathrm{m^2},2\,\mathrm{mm})$ and
$(1\,\mathrm{m^2},5\,\mathrm{mm})$ lie below the modeled onset within
the evaluated range. The $1\,\mathrm{m^2}$ plate at $d=5\,\mathrm{mm}$
gives $\mathcal R=0.053$. The marked geometry $(0.15\,\mathrm{m^2},20\,\mathrm{mm})$ lies just outside the plotted thin-plate range, with $d/L_x\simeq0.052$ compared
with the adopted cutoff $d/L_x\leq0.05$.

\section{Reach projections for different slab areas and thicknesses}
\label{app:mnf2reach}

\begin{figure*}[!b]
    \centering
    \includegraphics[width=0.88\textwidth]{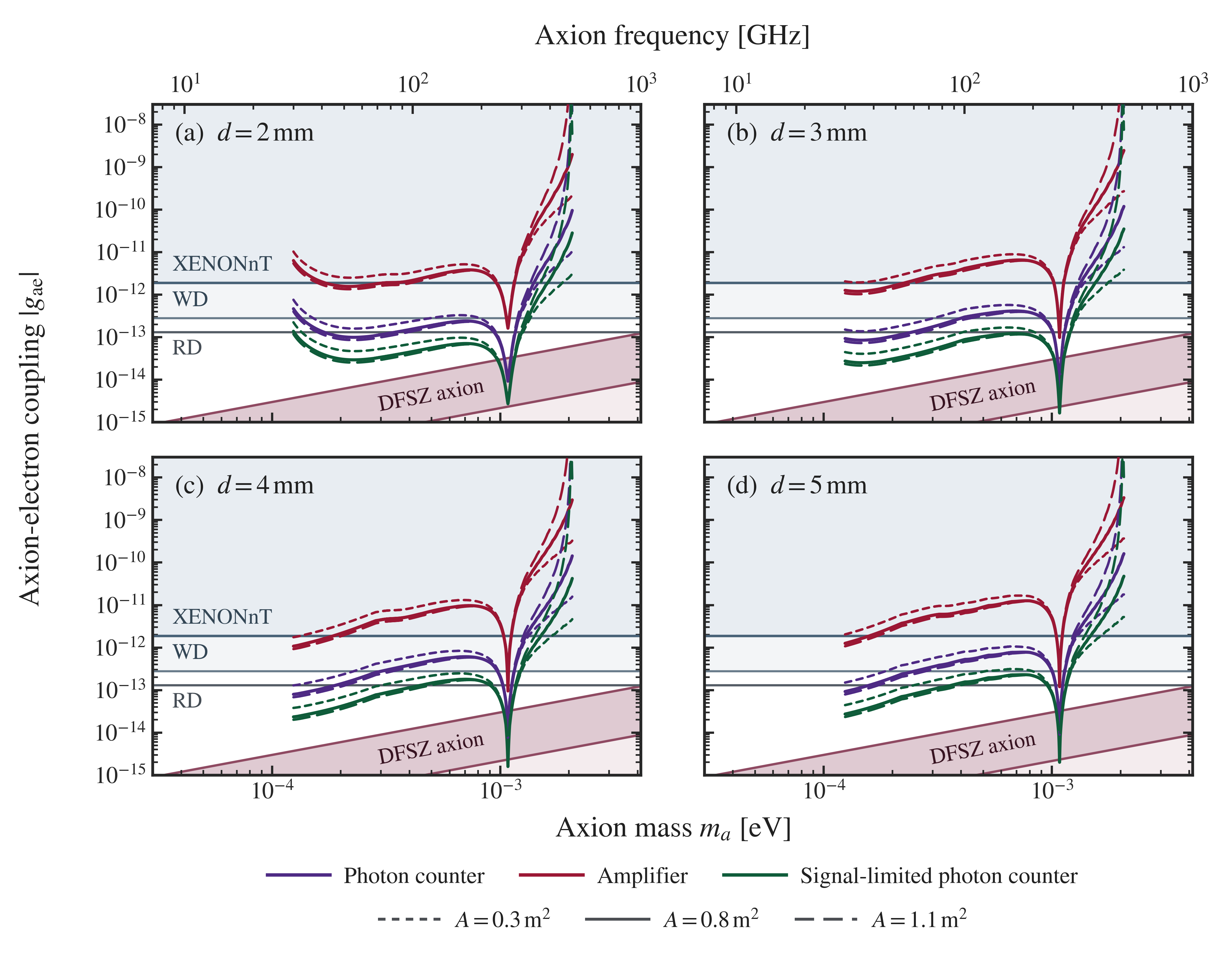}
    \caption{Projected reach in the dimensionless axion--electron coupling
    \(g_{ae}\) of Eq.~(1) for a total scan time of \(10\,\mathrm{yr}\) over
    \(30\)--\(500\,\mathrm{GHz}\). Panels (a)--(d) correspond to slab
    thicknesses \(d=2,\,3,\,4,\) and \(5\,\mathrm{mm}\), respectively.
    Short-dashed, solid, and long-dashed curves denote per-slab areas
    \(A=0.3,\,0.8,\) and \(1.1\,\mathrm{m^2}\), respectively. Purple, red,
    and green denote photon counting, amplifier readout, and ideal
    signal-limited photon counting. The projections impose
    \(N_{\max}=100\) and \(L_{\max}=1\,\mathrm{m}\) and use
    \(\tau=2\,\mu\mathrm{s}\) and the $\Delta B=1$ mT.
    The shaded diagonal band shows the adopted DFSZ benchmark range.
    Horizontal lines mark the XENONnT~\cite{XENON:2022ltv}, White dwarfs (WD)~\cite{MillerBertolami:2014rka}, and the Red giants (RD) bound~\cite{Capozzi:2020cbu}. The rose shading denotes the QCD axion benchmark region, with the DFSZ band highlighted and the KSVZ benchmark shown as its lower edge.}
    \label{fig:mnf2-area-thickness-reach}
\end{figure*}
In this section, we show the effect of varying the slab area $A$ and the slab thickness $d$ on our projected sensitivity. We use combinations of area and thickness parameters consistent with the nonlinear fracture calculations in Section~\ref{app:breaking}, which are denoted by the diamond markers in Fig.~\ref{fig:mnf2-fracture-4p2k}. At fixed axion mass $m_a$ and slab thickness \(d\), the signal
power scales as \(P_{\mathrm{sig}}\propto
\lvert g_{ae}\rvert^2 A\lvert \F_0\rvert_{\mathrm{RMS}}^2\).
For a fixed receiver threshold, this gives
\begin{equation}
    \lvert g_{ae}\rvert_{\mathrm{reach}}
    \propto
    \left[
        A\,\operatorname{sinc}^{4}\!\left(
            \frac{\pi \nu_a v_a \sqrt{A}}{\sqrt{3}}
        \right)
    \right]^{-1/2}\, .
    \label{eq:mnf2-area-reach-scaling}
\end{equation}
At small axion masses ($m_a \ll 1/(v_a \sqrt{A})$) the reach improves as \(A^{-1/2}\), at large masses it worsens by increasing the area as $A^{1/2}$, due to the smaller overlap between the rapidly oscillating axion and the magnon mode which is approximately constant over $A$. We see both effects clearly in Fig.~\ref{fig:mnf2-area-thickness-reach}. One can take as reference the solid curve, corresponding to the intermediate area $A=0.8$~m$^2$, and notice that the dashed and dotted lines are inverted below and above the sensitivity peak at one meV. At low frequencies larger areas are preferred, but these larger areas worsen the sensitivity at high frequencies.

The slab thickness enters both the single-slab emission amplitude and
the multilayer response and it is not as trivial to give a simple formula for its impact on the sensitivity. However, we can still give a qualitative description of the result. Below and above the sensitivity dip at one meV, the reach worsens as $d$ is increased. First of all, increasing $d$ can increase absorption within each slab, reducing the power transmitted from the preceding layers.
Then, on the low-mass shoulder of the dip, below 261.3 GHz, a thicker slab must be tuned closer to the magnon resonance to operate in the same Fabry--P\'erot mode. At this smaller detuning, the finite magnon linewidth reduces transmission through the slabs and weakens the coherent buildup of the emitted field. 

A more striking effect of increasing $d$ is that it makes the sensitivity peak deeper and narrower. It is deeper because the optimal sensitivity is achieved for $\text{Re}(n)=\pi/( \w_a d)$, so $\text{Re}(\mu)\propto 1/d^2$. For $n \cot(n \w_a d/2)\ll \mu \ll 1$, $P_{\rm sig} \propto 1/|\mu|^2 \propto d^4$ (see Eq.~\eqref{eq:MvsB}). So as long as $n\cot(n \w_a d/2)$ and $\mu$ are kept small by the choice of $\w_\nu$ the power increases with $d$, deepening the peak. The peak is also narrower because the optimal sensitivity requires a detuning, between $m_a$ and the magnon, equal to $\Delta \w \simeq \mu \w_M$. As long as the magnon linewidth remains smaller than $\Delta \w$ absorption remains small, but the magnon linewidth increases as $|\w-\w_0|$, moving away from the sensitivity dip at $\w_0$. Hence the region where the sensitivity is maximized scales as $|\w-\w_0|\lesssim \Delta \w \sim \mu \sim 1/d^2$.

In addition to this qualitative discussion, we also find useful to give some numbers. Near the zero-field magnon resonance at \(261.3\,\mathrm{GHz}\)
(\(m_a\simeq1.081\,\mathrm{meV}\)), the strongest reach among the
geometries considered is obtained for \(d=4\,\mathrm{mm}\) and
\(A=0.8\,\mathrm{m^2}\). For the slab area considered in Fig.~\ref{fig:mnf2-area-thickness-reach}, at $d=5\,\mathrm{mm}$, the lower transmission and stronger reflection of each slab reduce the coherent buildup of the emitted fields. The resulting signal power at the detector is smaller, even though each slab emits a stronger field. The projected limits are
\(\lvert g_{ae}\rvert\simeq5.4\times10^{-15}\) for photon counting,
\(9.5\times10^{-14}\) for amplifier readout, and \(1.6\times10^{-15}\)
in the ideal signal-limited case [Fig.~\ref{fig:mnf2-area-thickness-reach}].
At the same area, photon counting falls below the upper edge of the
plotted DFSZ band over a wider interval for \(d=2\,\mathrm{mm}\)
(approximately \(252.1\)--\(269.5\,\mathrm{GHz}\)) than for
\(d=4\,\mathrm{mm}\) (approximately \(257.8\)--\(264.6\,\mathrm{GHz}\)).
For the \(4\,\mathrm{mm}\) geometry, the ideal signal-limited curve
also extends below the lower DFSZ edge over approximately
\(260.8\)--\(261.8\,\mathrm{GHz}\). The amplifier projections remain
above the upper DFSZ edge throughout the scan
[Fig.~\ref{fig:mnf2-area-thickness-reach}].

\section{Reach projections for different magnon lifetimes}
\label{app:reachmagnonlifetimes}

\begin{figure*}[!htb]
    \centering
    \includegraphics[width=0.68\linewidth]{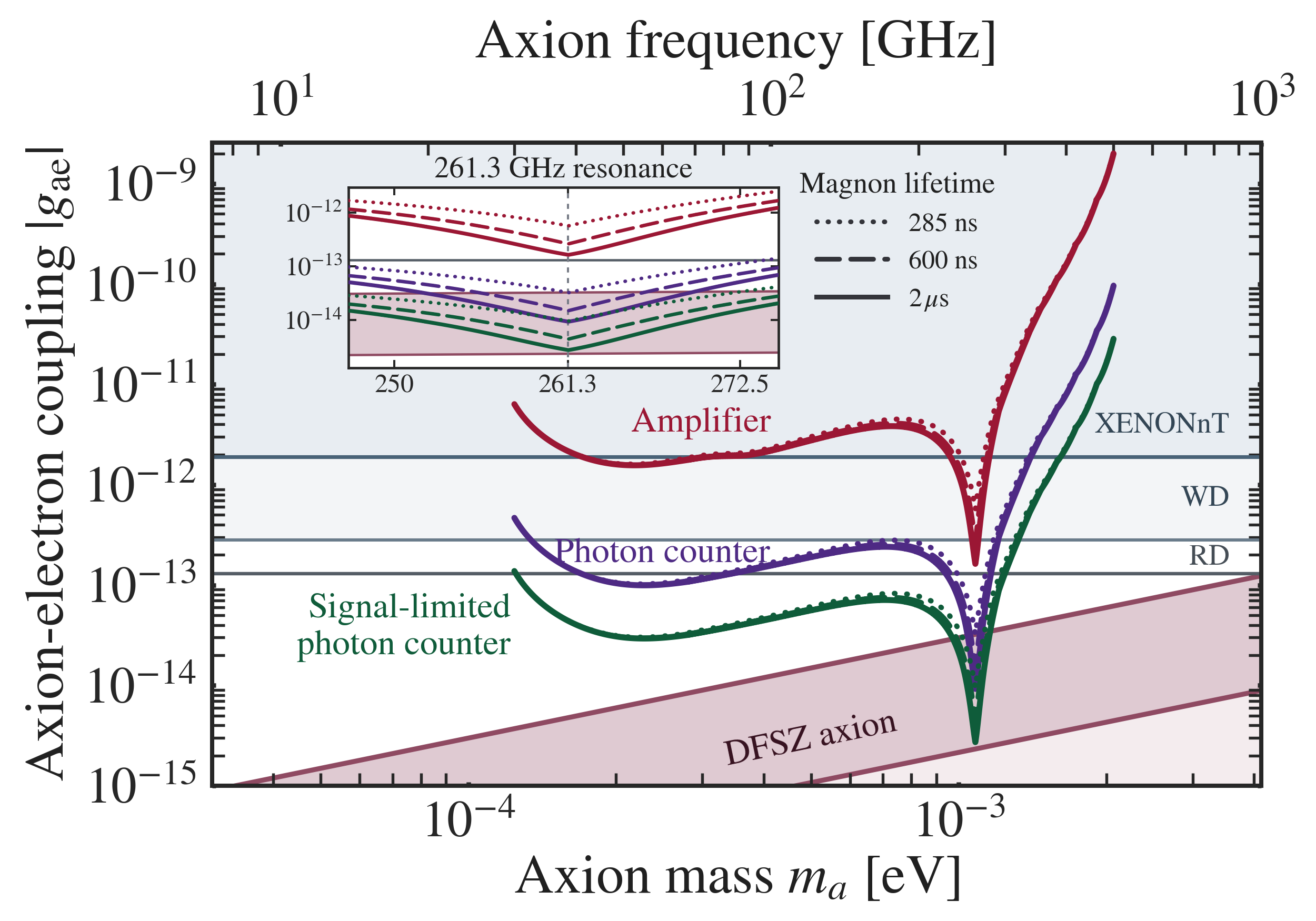}
    \caption{Projected 10-year MnF$_2$ reach for the amplifier (red),
    photon counter (purple), and signal-limited photon counter (green).
    Dotted, dashed, and solid readout curves correspond to
    $\tau=285\,\mathrm{ns}$, $600\,\mathrm{ns}$, and
    $2\,\mu\mathrm{s}$, respectively. The inset zooms in on the
    $261.3\,\mathrm{GHz}$ resonance. The rose-shaded band shows
    the DFSZ axion.}
    \label{fig:mnf2-reach-lifetimes}
\end{figure*}

Figure~\ref{fig:mnf2-reach-lifetimes} compares the projected
axion--electron coupling reach for magnon lifetimes of
$285\,\mathrm{ns}$, $600\,\mathrm{ns}$, and $2\,\mu\mathrm{s}$.
All three projections use the same 10-year scan normalization,
with slab area $A=0.8\,\mathrm{m^2}$, thickness $d=2\,\mathrm{mm}$,
$N_{\max}=100$, $L_{\max}=1\,\mathrm{m}$, and
$\Delta B_{\max}=1\,\mathrm{mT}$ at the $9\,\mathrm{T}$ reference field. The intrinsic magnon linewidth, $\Delta f_{\rm int}=1/(\pi\tau)$,
decreases from $1.12\,\mathrm{MHz}$ at $285\,\mathrm{ns}$ to
$0.531\,\mathrm{MHz}$ at $600\,\mathrm{ns}$ and
$0.159\,\mathrm{MHz}$ at $2\,\mu\mathrm{s}$. This narrowing has its
largest effect on the reach near the $261.3\,\mathrm{GHz}$ resonance,
where the small bias field limits inhomogeneous broadening. At
frequencies that require a larger bias field, inhomogeneous broadening
contributes more to the effective linewidth and the lifetime curves
for each readout lie closer together
[Fig.~\ref{fig:mnf2-reach-lifetimes}].

At $261.3\,\mathrm{GHz}$, the projected photon-counter reach is
$|g_{ae}|=\{3.21,\,1.48,\,0.925\}\times10^{-14}$ in order of
increasing lifetime. The $285\,\mathrm{ns}$ projection lies about
$0.6\%$ below the upper DFSZ envelope ($|C_{ae}|=1/3$) at this
frequency. Increasing the lifetime to $2\,\mu\mathrm{s}$ lowers the
projected coupling threshold by a factor of about $3.5$. The
$600\,\mathrm{ns}$ and $2\,\mu\mathrm{s}$ projections also reach the
DFSZ $\tan\beta=1$ benchmark ($|C_{ae}|=1/6$), which lies at half
the upper-envelope coupling.

\end{document}